\documentclass{article}

\usepackage{arxiv}

\usepackage[T1]{fontenc}
\usepackage{amsmath,amssymb}
\usepackage{bm}
\usepackage{graphicx}
\usepackage{subcaption}
\usepackage[ruled,vlined,linesnumbered]{algorithm2e}
\usepackage{siunitx}
\DeclareSIUnit{\tu}{time}
\DeclareSIUnit{\pop}{pop}
\DeclareSIUnit{\yr}{yr}
\usepackage{microtype}
\usepackage{authblk}
\usepackage[numbers,sort&compress]{natbib}
\usepackage[hidelinks]{hyperref}
\usepackage[capitalise]{cleveref}

\newcommand{\papertitle}{Sparsity-Promoting Polynomial Transport Maps for Bayesian Model Updating}
\title{\papertitle}
\renewcommand{\shorttitle}{Sparsity-Promoting Polynomial Transport Maps}
\date{}

\newsavebox{\orcidicon}
\sbox{\orcidicon}{\includegraphics[height=1.4ex]{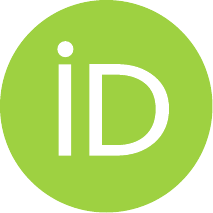}}
\DeclareRobustCommand{\orcidlink}[1]{\href{https://orcid.org/#1}{\usebox{\orcidicon}}}

\author[1,2]{Lukas Fritsch~\orcidlink{0009-0000-0998-7479}%
  }
\author[3]{Jan Grashorn~\orcidlink{0000-0003-1820-1372}%
  }
\author[1]{Matteo Broggi~\orcidlink{0000-0002-3683-3907}%
  }
\author[4,2]{Ludovic Chamoin~\orcidlink{0000-0002-8361-0757}%
  }
\author[1,2,5,6]{Michael Beer~\orcidlink{0000-0002-0611-0345}%
  }

\affil[1]{Institute for Risk and Reliability, Leibniz University Hannover,
  Callinstr. 34, 30167 Hannover, Germany}
\affil[2]{International Research Training Group 2657, Leibniz University Hannover,
  Appelstr. 11/11a, 30167 Hannover, Germany}
\affil[3]{Chair of Engineering Materials and Building Preservation, Helmut Schmidt University,
  Holstenhofweg 85, 22043 Hamburg, Germany}
\affil[4]{Université Paris-Saclay, CentraleSupélec, ENS Paris-Saclay, CNRS,
  Laboratoire de Mécanique Paris-Saclay (LMPS), 4 avenue des sciences, 91190 Gif-sur-Yvette, France}
\affil[5]{Department of Civil and Environmental Engineering, University of Liverpool,
  Liverpool L69 3GH, UK}
\affil[6]{International Joint Research Center for Resilient Infrastructure and
  International Joint Research Center for Engineering Reliability and Stochastic Mechanics,
  Tongji University, 1239 Siping Road, 200092 Shanghai, People's Republic of China}

\hypersetup{
  pdftitle={\papertitle},
  pdfauthor={Lukas Fritsch, Jan Grashorn, Matteo Broggi, Ludovic Chamoin, Michael Beer},
  pdfkeywords={Bayesian inference, Variational inference, Transport maps, Sparse bases, Regularization}
}

\begin{document}
\maketitle

\begin{abstract}
    Bayesian model updating is often computationally demanding because evaluating the posterior may require many expensive simulations of the engineering model. Transport maps provide a variational alternative by transforming a simple reference distribution into an approximation of the posterior, turning the sampling problem into a deterministic optimization problem. For polynomial transport maps, the choice and number of basis functions strongly influence both accuracy and computational cost. This study compares sparsity-promoting strategies for polynomial transport maps, including total-order, hyperbolic, no-mixed, and diagonal truncations, adaptive basis enrichment, and regression-inspired $\ell_1$--$\ell_2$ regularization. We compare the methods using the Bhattacharyya distance and total target evaluations. The six analytical and engineering targets range in dimension from 5 to 26 and include a thermal conductivity inverse problem. We fit each map configuration using ten independently generated designs at each of four quadrature sizes. Across targets, hyperbolic truncation offers a favorable accuracy--cost trade-off at the larger quadrature sizes. Adaptive enrichment achieves consistently competitive accuracy at the two intermediate sizes, with higher fitting costs. A separate sensitivity study shows that the effect of regularization depends on both the target and the quadrature size. Overall, basis adaptation and coefficient regularization provide complementary approaches for controlling polynomial transport-map complexity in Bayesian model updating.

\end{abstract}

\section{Introduction}\label{sec:intro}
Engineering models depend on parameters that are often uncertain, only partially known, or difficult to measure directly. Parameter calibration uses experimental or observational data to infer these quantities and thereby improve the predictive capability of the model \cite{beck1998,kennedy2001}. This task arises across a wide range of engineering applications, including material modeling \cite{rappel2020}, structural identification \cite{huang2019}, and the modeling of dynamical systems \cite{yuen2010}. It is complicated by measurement noise, limited observations, model discrepancies, and the often nonlinear dependence of model predictions on the parameters \cite{kennedy2001}. Different parameter values may therefore provide similarly plausible explanations of the data. Calibration should account for parameter uncertainty and dependencies as well as a preferred estimate \cite{chamoin2025}.

Bayesian model updating provides a framework for addressing these difficulties. It combines prior information about the parameters with observations through a likelihood and represents the result as a posterior probability distribution \cite{beck1998}. The posterior describes parameter uncertainty and dependence and can capture non-Gaussian features. Repeated likelihood evaluations generally require many forward-model simulations.

Markov chain Monte Carlo (MCMC) methods are among the most widely used
approaches for exploring such posteriors. They require only pointwise
evaluations of the unnormalized posterior and can, in principle, represent
distributions with arbitrary nonlinear or multimodal structure
\cite{lye2021}. However, successive MCMC samples are correlated and a large
number of posterior evaluations may be required to obtain an effective sample
set. Burn-in, slow mixing, and inefficient exploration of strongly correlated
or anisotropic posteriors can make the computational cost prohibitive when
each likelihood evaluation involves a costly dynamical simulation. These
difficulties motivate alternatives that replace repeated posterior sampling
with the solution of an optimization problem.
Beyond conventional MCMC \cite{hastings1970}, sequential sampling methods such as transitional
MCMC (TMCMC) \cite{ching2007}, gradient-informed methods such as Hamiltonian
Monte Carlo \cite{duane1987}, and structural-reliability-based formulations \cite{straub2015} have been applied to Bayesian model updating.
Surrogate-based approaches can instead approximate the likelihood or posterior
through spectral likelihood expansions and stochastic spectral embedding
\cite{nagel2016a,wagner2021a} or Gaussian processes \cite{valdebenito2026}. These methods can reduce the cost of posterior
exploration, but their performance depends on the sampling strategy or on the
accuracy of the surrogate representation.

Variational inference approximates the posterior by minimizing a divergence over a parameterized family \cite{blei2017}. Transport-based methods, including normalizing flows \cite{rezende2015}, construct this family by mapping a simple reference distribution through invertible transformations. Once fitted, a transport map (TM) supports repeated sampling and evaluation of the induced density. These methods draw on measure transport and optimal transport \cite{monge1781,villani2009,carlier2010}. In the formulation used here, the objective measures the divergence between the map-induced and target densities \cite{marzouk2016}.

The seminal contributions of \citet{elmoselhy2012} and \citet{marzouk2016} established triangular transport maps based on the Knothe--Rosenblatt rearrangement \cite{knothe1957,rosenblatt1952} as a central methodology for transport-based inference. Their triangular dependency structure yields a tractable Jacobian and permits sequential inversion while retaining sufficient flexibility to represent non-Gaussian and correlated target distributions \cite{ramgraber2025}. TMs have been developed for both map-from-density and map-from-samples settings, and recent work has considered derivative-free and sequential construction procedures \cite{sharp2026,wu2026}.
Alternative parameterizations exploit low-dimensional structure through low-rank couplings and lazy maps, which concentrate the nonlinear transport on a few informative parameter directions while leaving the complementary directions unchanged \cite{spantini2018,brennan2020,parno2016}. \citet{zahm2022} identify such a likelihood-informed subspace from the dominant generalized eigenvectors of the posterior second-moment matrix of the log-likelihood gradient and bound the error from discarding the remaining directions in terms of the Kullback--Leibler (KL) divergence. Another class of transport maps uses tensor-train representations for high-dimensional problems \cite{cui2022,zanger2024}.

In a geothermal-monitoring application \cite{thibaut2022}, triangular transport maps are learned from samples in a reduced space to generate conditional posterior samples for Bayesian experimental design. In structural mechanics \cite{rubio2019a}, polynomial transport maps are combined with model order reduction to enable real-time sequential Bayesian updating for predicting crack growth in concrete structures from digital image correlation measurements. \citet{han2026} use TMs to infer parameters of Fokker--Planck equations. \citet{tyagi2026} apply TMs constructed with tensor trains to propagate uncertainty in reliability analysis. Applications beyond engineering include density estimation in biology \cite{lopez-marrero2024}.

In this work, we consider polynomial parameterizations of triangular transport maps. As in polynomial chaos expansions (PCEs), the basis determines which terms appear in each map component. This representation allows efficient evaluation of the component derivatives and the map Jacobian. A principal computational limitation is that the number of coefficients grows rapidly with the parameter dimension and polynomial degree. The resulting optimization problem can become expensive and poorly conditioned, especially when the number of coefficients is large relative to the available quadrature or training samples \cite{parno2018,ramgraber2025}.

The sparsity-of-effects principle suggests that many high-order or high-dimensional interactions may contribute little to the posterior representation \cite{montgomery2020}. Sparse polynomial chaos expansions have led to a range of truncation and adaptive-selection strategies for exploiting this structure \cite{blatman2011,lüthen2021}. Sparsity can also be promoted during coefficient optimization through regularization. In particular, an $\ell_1$ penalty, as used in LASSO-type methods, encourages unimportant coefficients to become small or vanish, whereas an $\ell_2$ penalty improves stability and controls the overall coefficient magnitude \cite{tibshirani1996,zou2005}. Combining the penalties through elastic-net regularization complements explicit truncation of the polynomial basis.

For finite-dimensional transport maps on bounded domains, \citet{zech2022} derive sparse polynomial approximations under the assumption that the reference and target densities are positive and analytic. They use variable-dependent estimates of polynomial coefficient decay to define anisotropic multi-index sets that retain the terms expected to contribute most. They establish exponential convergence of the best approximation in these sets. The resulting index sets provide an a priori basis construction when suitable regularity information is available.

The main contribution of this work is a controlled comparison of sparsity strategies for triangular transport maps fitted from target densities. We use affine, total-order, no-mixed, diagonal, and adaptive maps as baselines for two adaptations of existing techniques. The first uses the hyperbolic $q$-pseudo-norm from sparse polynomial chaos to truncate the transport-map basis \cite{blatman2011,lüthen2021}. The second applies elastic-net regularization selectively to the nonlinear coefficients in the density-based objective. We compare approximation accuracy and total target evaluations across five analytical and engineering benchmarks. For each target and quadrature size, the methods share a fitting design within each replication.

\Cref{sec:methodology} introduces Bayesian inference and transport maps. \Cref{sec:sparse} presents fixed and adaptive basis constructions and coefficient regularization. \Cref{sec:examples} describes the experimental setup and benchmark problems, compares approximation accuracy and construction cost, and reports sensitivity to the regularization parameters. \Cref{sec:discussion} interprets the results and discusses limitations and future work. \Cref{sec:conclusion} summarizes the main findings.

\section{Methodology}\label{sec:methodology}

This section summarizes the standard Bayesian formulation \cite{beck1998} and triangular map construction \cite{elmoselhy2012,marzouk2016}.

\subsection{Bayesian Inference}
Consider an inverse problem where we seek to estimate the unknown parameters $\boldsymbol{\theta} \in \mathcal{D}_{\boldsymbol{\Theta}} \subset \mathbb{R}^d$ of a computational model $\mathcal{M}: \mathcal{D}_{\boldsymbol{\Theta}} \to \mathcal{D}_{\boldsymbol{Y}}$. Here, $\boldsymbol{y} = \mathcal{M}(\boldsymbol{\theta}) \in \mathcal{D}_{\boldsymbol{Y}} \subset \mathbb{R}^n$ denotes the response quantity of interest.
We infer the model parameters $\boldsymbol{\theta}$ by comparing predicted responses with the observed data $\boldsymbol{D}\in\mathbb{R}^{n\times m}$, which comprise $m$ observations of an $n$-dimensional response.
Such inverse problems are generally ill-posed, and numerous probabilistic and non-probabilistic approaches have been developed to address them \cite{chamoin2025}.

Bayesian inference casts this inverse problem in a probabilistic framework, thereby accounting for uncertainty in the parameters and observations \cite{beck1998}. Probability density functions (PDFs) describe the uncertainty in $\boldsymbol{\theta}$ and are updated through Bayes' theorem.
The \emph{prior} PDF $p(\boldsymbol{\theta})$ encodes pre-experimental knowledge about the parameters, and the \emph{likelihood} $\mathcal{L}(\boldsymbol{D} |\boldsymbol{\theta})$ quantifies the consistency of the observed data with a given parameter choice $\boldsymbol{\theta}$.
The likelihood depends strongly on the assumed noise model \cite{lye2021}.
Bayes' theorem combines both sources of information into the \emph{posterior}:
\begin{equation}
    p(\boldsymbol{\theta} |\boldsymbol{D}) =
    \frac{\mathcal{L}(\boldsymbol{D} |\boldsymbol{\theta}) \, p(\boldsymbol{\theta})}{p(\boldsymbol{D})},
    \label{eq:bayes}
\end{equation}
where $p(\boldsymbol{D}) = \int_{\mathcal{D}_{\boldsymbol{\Theta}}} \mathcal{L}(\boldsymbol{D} |\boldsymbol{\theta})
    \, p(\boldsymbol{\theta}) \, \mathrm{d}\boldsymbol{\theta}$ denotes the model evidence.
Computing $p(\boldsymbol{D})$ can be expensive because each integrand evaluation requires a forward-model call, although a reduced-order model may make integration tractable \cite{rubio2019a,rubio2019}. Map construction uses the unnormalized posterior
\begin{equation}
    p(\boldsymbol{\theta} |\boldsymbol{D}) \propto \mathcal{L}(\boldsymbol{D} |\boldsymbol{\theta}) \, p(\boldsymbol{\theta}),
    \label{eq:bayes-unnormalized}
\end{equation}
which can be evaluated at any $\boldsymbol{\theta}$ with a single forward-model call \cite{marzouk2016}.

\subsection{Transport Maps}

Measure transport provides a framework for Bayesian inference based on an invertible map $T$ \cite{villani2009}.
A transport map transforms a variable with a simple reference density $\rho(\boldsymbol{z})$, typically a $d$-dimensional standard Gaussian, into one with the target density $\pi(\boldsymbol{\theta})$ \cite{marzouk2016,ramgraber2025}.
In the Bayesian inverse problems considered here, the normalized target $\pi(\boldsymbol{\theta})$ is the posterior in \cref{eq:bayes}. When the normalizing constant is unknown, we evaluate the unnormalized density from \cref{eq:bayes-unnormalized}, which we write as
\begin{equation}
    \widetilde{\pi}(\boldsymbol{\theta})
    =
    \mathcal{L}(\boldsymbol{D}|\boldsymbol{\theta})\,p(\boldsymbol{\theta})
    =
    p(\boldsymbol{D})\,\pi(\boldsymbol{\theta}).
    \label{eq:unnormalized-target}
\end{equation}
Formally, the map $T: \mathcal{D}_{\boldsymbol{Z}} \to \mathcal{D}_{\boldsymbol{\Theta}}$ defines a deterministic and invertible coupling of the variables as $\boldsymbol{\theta} = T(\boldsymbol{z})$ and $\boldsymbol{z} = T^{-1}(\boldsymbol{\theta})$. The change-of-variables formula expresses the normalized target density in terms of the reference density and the inverse transport map
\begin{equation}
    \pi(\boldsymbol{\theta}) = T_{\#}\rho = \rho\big(T^{-1}(\boldsymbol{\theta})\big)\left|\det\nabla T^{-1}(\boldsymbol{\theta})\right|.
    \label{eq:pushforward}
\end{equation}
For a one-dimensional uniform reference distribution $\rho \sim \mathcal{U}(0,1)$, the transport map $T$ coincides with the inverse cumulative distribution function (CDF) of the target distribution \cite{wu2025c}. Sampling via $T$ is therefore equivalent to inverse transform sampling \cite{devroye1986}.

The \emph{Knothe--Rosenblatt} rearrangement \cite{knothe1957,rosenblatt1952} gives a \emph{triangular} transport map \cite{villani2009,elmoselhy2012} of the form
\begin{equation}
    T(\boldsymbol{z}) =
    \begin{pmatrix}
        T_1(z_1)     \\
        T_2(z_1,z_2) \\
        \vdots       \\
        T_d(z_1,\ldots,z_d)
    \end{pmatrix}.
\end{equation}
The triangular structure simplifies Jacobian evaluation. Each component $T_k$ depends only on the first $k$ reference variables, so the map can be inverted by solving a sequence of one-dimensional root-finding problems \cite{marzouk2016}. Polynomial parameterizations are typically employed to represent these map components, with monotone rectification applied to guarantee invertibility.
We denote the parameterized transport map as $T(\boldsymbol{a}, \boldsymbol{z})$, where $\boldsymbol{a}\in\mathbb{R}^{n_a}$ collects the coefficients of all $d$ components and $n_a=\sum_{k=1}^d |\mathcal{A}_k|$ is their total number.
Following \citet{marzouk2016}, each map component is constructed as
\begin{equation}
    T_k(\boldsymbol{a}_k, z_1,z_2,\ldots,z_k) = f_k(z_1,z_2,\ldots,z_{k-1},0;\boldsymbol{a}_k) + \int_{0}^{z_k} g\!\left(\partial_k f_k(z_1,z_2,\ldots,z_{k-1},\zeta;\boldsymbol{a}_k)\right)\,\mathrm{d}\zeta,
\end{equation}
where $f_k$ is a multivariate polynomial expansion, as in polynomial chaos,
\begin{equation}
    f_k(z_1,z_2,\ldots,z_k;\boldsymbol{a}_k) = \sum_{\boldsymbol{\alpha}\in\mathcal{A}_k} a_{k,\boldsymbol{\alpha}}\,\Psi_{\boldsymbol{\alpha}}(z_1,z_2,\ldots,z_k).
    \label{eq:f-function}
\end{equation}
$g:\mathbb{R}\to\mathbb{R}^{+}$ is a monotone rectifier function ensuring invertibility.
In this expansion, $a_{k,\boldsymbol{\alpha}}$ is the coefficient of the basis function $\Psi_{\boldsymbol{\alpha}}$ in component $k$. The admissible multi-index set $\mathcal{A}_k$ determines which basis functions are included, thereby controlling the parameterization. The resulting map approximates the pushforward in \cref{eq:pushforward} using a finite polynomial basis.

In the map-from-density formulation, we fit $\boldsymbol{a}$ by minimizing the reverse KL divergence $\mathcal{D}_{\mathrm{KL}}(T_{\#}\rho\,\|\,\pi)$. Applying the change of variables in \cref{eq:pushforward} and dropping terms independent of $\boldsymbol{a}$, namely the reference log-density and the target log-normalizing constant, gives the equivalent objective
\begin{equation}
    J(\boldsymbol{a})
    =
    \mathbb{E}_{\rho(\boldsymbol{z})}
    \!\left[
        -\log \widetilde{\pi}\bigl(T(\boldsymbol{a},\boldsymbol{z})\bigr)
        -\log \left|\det \nabla T(\boldsymbol{a},\boldsymbol{z})\right|
        \right].
    \label{eq:kl-divergence-loss}
\end{equation}
We approximate the expectation by quadrature to fit the coefficients,
\begin{equation}
    \boldsymbol{a}^{\star}
    =
    \arg\min_{\boldsymbol{a}} J(\boldsymbol{a})
    \;\approx\;
    \arg\min_{\boldsymbol{a}}
    \sum_{i=1}^{N} w_i
    \left[
        -\log \widetilde{\pi}\bigl(T(\boldsymbol{a},\boldsymbol{z}_i)\bigr)
        -\log \left|\det \nabla T(\boldsymbol{a},\boldsymbol{z}_i)\right|
        \right],
    \label{eq:min-kl-divergence-loss}
\end{equation}
where $(\boldsymbol{z}_i,w_i)$ are quadrature points and weights for $\rho$. The quadrature can use deterministic rules or (quasi-)Monte Carlo samples \cite{grashorn2024}.
Gradient-based optimization methods such as the L-BFGS algorithm \cite{liu1989} are typically employed, necessitating the computation of gradients of both the target density and the computational model in Bayesian inference applications.

\section{Sparse Transport Map Construction}\label{sec:sparse}

Triangular transport maps provide an expressive variational family, but naive polynomial parameterizations suffer from the curse of dimensionality. The number of coefficients in \cref{eq:f-function} grows combinatorially with the dimension and polynomial degree, making optimization prohibitively expensive when target-density evaluations are costly \cite{marzouk2016,ramgraber2025,grashorn2024}.
We investigate two adaptations for triangular transport maps fitted directly to a target density. \emph{Hyperbolic basis truncation} adapts a criterion from sparse polynomial chaos to control which nonlinear interactions enter the basis. \emph{Selective elastic-net regularization} shrinks nonlinear coefficients during fitting while leaving the affine coefficients unpenalized. The established fixed and adaptive basis constructions described below serve as baselines in the benchmark. \Cref{fig:tm-setups} illustrates the map constructions considered in this section.

\subsection{Sparse Bases}
Sparse multi-index sets limit basis growth by retaining the most relevant polynomial interactions, following ideas from sparse PCE \cite{blatman2011,lüthen2021}. Sparse multi-index sets and adaptive enrichment algorithms serve as transport-map counterparts to adaptive sparse PCE \cite{lüthen2022}, providing principled ways to control basis size, restrict interaction order, and allocate basis functions to directions that most improve the map.

\citet{marzouk2016} introduced several multivariate bases for sparse transport map construction. The \emph{total-order} basis retains all polynomial terms up to degree $p_{\max}$ involving the first $k$ variables, thereby allowing low-order interactions while controlling the basis size:
\begin{equation}
    \mathcal{A}_k^{\mathrm{TO}}
    =
    \left\{
    \boldsymbol{\alpha}\in\mathbb{N}_0^d :
    \|\boldsymbol{\alpha}\|_1 \le p_{\max},\;
    \alpha_i = 0\ \forall i>k
    \right\}.
    \label{eq:to}
\end{equation}

The \emph{no-mixed} basis restricts each basis term to depend on at most one active variable, so that interaction terms between different variables are excluded:
\begin{equation}
    \mathcal{A}_k^{\mathrm{NM}}
    =
    \left\{
    \boldsymbol{\alpha}\in\mathbb{N}_0^d :
    \|\boldsymbol{\alpha}\|_1 \le p_{\max},\;
    \alpha_i\alpha_j = 0\ \forall i\neq j,\;
    \alpha_i = 0\ \forall i>k
    \right\}.
\end{equation}

The \emph{diagonal} basis keeps only single-variable terms aligned with the $k$th dimension, yielding the sparsest of the fixed constructions:
\begin{equation}
    \mathcal{A}_k^{\mathrm{D}}
    =
    \left\{
    \boldsymbol{\alpha}\in\mathbb{N}_0^d :
    \|\boldsymbol{\alpha}\|_1 \le p_{\max},\;
    \alpha_i = 0\ \forall i\neq k
    \right\}.
\end{equation}

\begin{figure}[htbp]
    \centering

    \begin{minipage}[c]{8.6cm}
        \centering

        \begin{subfigure}[t]{\textwidth}
            \centering
            \includegraphics{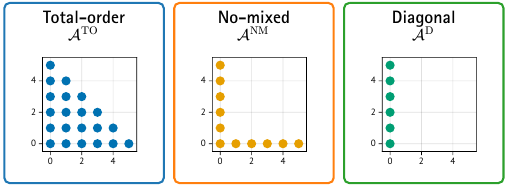}
            \caption{Fixed sparse maps.}
            \label{fig:tm-setups-fixed}
        \end{subfigure}

        \vspace{0.8em}

        \begin{subfigure}[t]{\textwidth}
            \centering
            \includegraphics{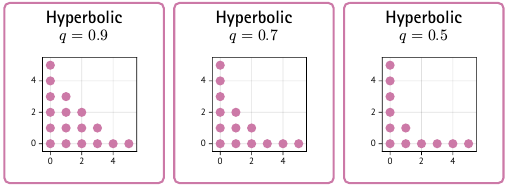}
            \caption{Hyperbolic maps.}
            \label{fig:tm-setups-hyperbolic}
        \end{subfigure}

        \vspace{0.8em}

        \begin{subfigure}[t]{\textwidth}
            \centering
            \includegraphics{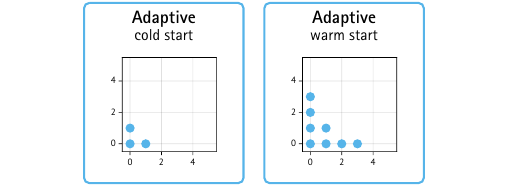}
            \caption{Adaptive maps.}
            \label{fig:tm-setups-adaptive}
        \end{subfigure}

    \end{minipage}
    \hspace{2.5em}
    \begin{minipage}[c]{3.5cm}
        \centering

        \begin{subfigure}[t]{\textwidth}
            \centering
            \includegraphics{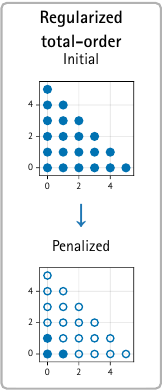}
            \caption{Regularization.}
            \label{fig:tm-setups-regularization}
        \end{subfigure}

    \end{minipage}

    \caption{
        Overview of the strategies used to control the complexity of polynomial transport-map expansions.
        \textbf{(a)} Fixed sparse bases,
        \textbf{(b)} hyperbolic basis truncation for three illustrative values of $q$,
        \textbf{(c)} adaptive basis enrichment,
        and \textbf{(d)} elastic-net regularization.
        The first three approaches reduce the candidate polynomial basis, whereas $\ell_1$ and $\ell_2$ regularization promote sparse nonlinear coefficients during coefficient optimization while leaving the underlying basis unchanged.
    }
    \label{fig:tm-setups}
\end{figure}

\Cref{fig:tm-setups-fixed} shows the terms in each of these three bases in two dimensions, with a maximum degree of $p_{\max}=5$ per dimension.

Hyperbolic truncation limits high-order interactions using a pseudo-norm $\|\boldsymbol{\alpha}\|_q$ adapted from sparse PCE \cite{blatman2011}.
\begin{equation}
    \mathcal{A}_k^{q}
    =
    \left\{
    \boldsymbol{\alpha}\in\mathbb{N}_0^d :
    \|\boldsymbol{\alpha}\|_q \le p_{\max},\;
    \alpha_i = 0\ \forall i>k
    \right\},\quad
    \|\boldsymbol{\alpha}\|_q
    =
    \left(\sum_{i=1}^{d}\alpha_i^q\right)^{1/q}, \quad 0 < q \leq 1.
\end{equation}
Varying $q$ provides a graded family of truncations between the total-order basis (\cref{eq:to}) at $q=1$ and increasingly interaction-sparse bases as $q$ decreases, as visualized in \cref{fig:tm-setups-hyperbolic}. Thus, the maximum polynomial degree $p_{\max}$ controls the overall approximation order, whereas $q$ controls how strongly higher-order interaction terms are excluded from the basis.

At low degrees, several truncations yield the same basis. The lowest-degree mixed term has two unit indices and a pseudo-norm of $2^{1/q}$. Thus, at $p_{\max}=2$, every hyperbolic truncation with $q<1$ coincides with the no-mixed basis. At $p_{\max}=3$, $q=0.5$ again gives the no-mixed basis. Both $q=0.7$ and $q=0.9$ admit the same mixed terms, which are products of two distinct first-degree factors.

\subsection{Adaptive Transport Maps}

The adaptive transport map (ATM) algorithm of \citet{baptista2023} starts from admissible sets $\mathcal{A}_k^{(0)}$ for components $k=1,\ldots,d$. At enrichment step $s$, the algorithm draws candidates for component $k$ from the reduced margin of $\mathcal{A}_k^{(s)}$, defined as
\begin{equation}
    \mathcal{A}_{\mathrm{RM}}(\mathcal{A}_k^{(s)})
    =
    \left\{
    \boldsymbol{\alpha}\in\mathbb{N}_0^d\setminus\mathcal{A}_k^{(s)} :
    \alpha_i=0\ \forall i>k,\quad
    \boldsymbol{\alpha}-\mathbf{e}_i\in\mathcal{A}_k^{(s)}\ \forall i\text{ with }\alpha_i>0
    \right\}.
    \label{eq:reduced-margin}
\end{equation}

Here, $\mathbf{e}_i$ denotes the $i$th unit vector. The reduced margin is the set of admissible new multi-indices all of whose immediate lower-order predecessors are already in the current basis, thereby identifying the next terms that can be added while preserving downward-closed enrichment. At each iteration, candidate terms are generated by increasing one component of an existing multi-index by one. The enrichment can therefore increase the polynomial degree in a selected variable, introduce additional variable interactions, or both. The algorithm ranks candidate pairs $(k,\boldsymbol{\alpha})$ by gradient sensitivity. The highest-ranked pair is
\begin{equation}
    (k^+,\boldsymbol{\alpha}^{+})
    =
    \arg\max_{\substack{1\le k\le d\\\boldsymbol{\alpha}\in\mathcal{A}_{\mathrm{RM}}(\mathcal{A}_k^{(s)})}}
    \left|
    \frac{\partial J}{\partial a_{k,\boldsymbol{\alpha}}}
    \right|.
    \label{eq:alpha-star}
\end{equation}

After each enrichment step, we reoptimize the coefficients. Enrichment continues until the total coefficient count $\sum_{k=1}^d |\mathcal{A}_k^{(s)}|$ reaches the prescribed budget $N_{\max}$. Algorithm~\ref{alg:adaptive-tm} summarizes the procedure.

\begin{algorithm}[htbp]
    \caption{Adaptive Transport Map Basis Construction}
    \label{alg:adaptive-tm}
    \DontPrintSemicolon

    \KwIn{Initial sets $\{\mathcal{A}_k^{(0)}\}_{k=1}^d$, total coefficient budget $N_{\max}$}
    \KwOut{Final sets $\{\mathcal{A}_k^{(s)}\}_{k=1}^d$ and optimized coefficients $\boldsymbol{a}$}

    Initialize $s \leftarrow 0$\;

    \While{$\sum_{k=1}^d |\mathcal{A}_k^{(s)}| < N_{\max}$}{
        Compute the reduced margin of each $\mathcal{A}_k^{(s)}$ using \cref{eq:reduced-margin}\;

        Select $(k^+,\boldsymbol{\alpha}^{+})$ by gradient sensitivity using \cref{eq:alpha-star}\;

        Set $\mathcal{A}_{k^+}^{(s+1)}\leftarrow\mathcal{A}_{k^+}^{(s)}\cup\{\boldsymbol{\alpha}^{+}\}$ and retain the other sets\;

        Reoptimize all coefficients on $\{\mathcal{A}_k^{(s+1)}\}_{k=1}^d$\;
        $s \leftarrow s+1$\;
    }
    \Return{$\{\mathcal{A}_k^{(s)}\}_{k=1}^d,\boldsymbol{a}$}\;
\end{algorithm}

\subsection{Regularized Coefficient Optimization}

As in other polynomial approximation methods, adding polynomial coefficients to the TM without a proportional increase in training information can lead to overfitting and poor generalization \cite{ramgraber2025}, motivating sparsity-promoting regularization \cite{jakeman2015,kougioumtzoglou2020}. Inspired by sparse regression techniques such as the LASSO \cite{tibshirani1996} and elastic-net regularization \cite{zou2005}, we add $\ell_1$ and $\ell_2$ penalties to the objective for fitting the coefficients.
\citet{ramgraber2025} also discuss regularization for constructing transport maps from samples.

The penalty term we introduce acts only on the nonlinear polynomial coefficients, leaving the affine coefficients unpenalized while promoting parsimonious higher-order corrections. Let

\begin{equation}
    \mathcal{A}_{\mathrm{NL}}
    =
    \left\{
    (k,\boldsymbol{\alpha}):
    1\le k\le d,\ \boldsymbol{\alpha}\in\mathcal{A}_k,\ \|\boldsymbol{\alpha}\|_1 \ge 2
    \right\},
\end{equation}
index the nonlinear coefficients, and let $\boldsymbol{a}_{\mathrm{NL}}$ collect the entries $a_{k,\boldsymbol{\alpha}}$ indexed by $\mathcal{A}_{\mathrm{NL}}$. We fit the map coefficients by minimizing the sum of the KL divergence loss from \cref{eq:kl-divergence-loss,eq:min-kl-divergence-loss} and the $\ell_1$ and $\ell_2$ penalties.
\begin{equation}
    \boldsymbol{a}^{\star}
    =
    \arg\min_{\boldsymbol{a}} J^{\mathsf{reg}}(\boldsymbol{a}) = \arg\min_{\boldsymbol{a}}
    \left[
        J(\boldsymbol{a}) +
        \lambda_1\left\|\boldsymbol{a}_{\mathrm{NL}}\right\|_{1,\varepsilon}+\frac{\lambda_2}{2}\left\|\boldsymbol{a}_{\mathrm{NL}}\right\|_2^2
        \right].
    \label{eq:elastic-net}
\end{equation}
To ensure differentiability, we approximate the $\ell_1$ penalty using a smoothing parameter $\varepsilon$ \cite{lee2006,schmidt2007}.
\begin{equation}
    \left\|
    \boldsymbol{a}_{\mathrm{NL}}
    \right\|_{1,\varepsilon}
    =
    \sum_{(k,\boldsymbol{\alpha})\in\mathcal{A}_{\mathrm{NL}}}
    \sqrt{a_{k,\boldsymbol{\alpha}}^2+\varepsilon^2}.
    \label{eq:smooth_l1}
\end{equation}
The parameters $\lambda_1$ and $\lambda_2$ control the strength of the two penalties.

The smooth penalty shrinks nonlinear coefficients and generally leaves them nonzero. Its contribution to the objective at $\boldsymbol{a}_{\mathrm{NL}}=\boldsymbol{0}$ is $\lambda_1\lvert\mathcal{A}_{\mathrm{NL}}\rvert\varepsilon$. Subtracting $\varepsilon$ inside each summand gives a penalty that vanishes at the origin and shifts the objective by a constant for a fixed basis. Its gradient and minimizers are unchanged. The benchmark implementation uses the form in \cref{eq:smooth_l1}. The parameter $\varepsilon$ sets the transition scale for each coefficient. After subtracting the constant, the penalty is approximately quadratic for $\lvert a_{k,\boldsymbol{\alpha}}\rvert\ll\varepsilon$ and approximately linear in its magnitude for $\lvert a_{k,\boldsymbol{\alpha}}\rvert\gg\varepsilon$. We use $\varepsilon=10^{-5}$ for the main benchmark and test values two orders of magnitude smaller and larger in \cref{sec:regularization-sensitivity} to assess how smoothing affects accuracy.

We use the same L-BFGS algorithm for the regularized and unregularized problems. Algorithm~\ref{alg:elastic-net} summarizes the procedure.

\begin{algorithm}[htbp]
    \caption{Regularized Transport Map Optimization}
    \label{alg:elastic-net}
    \DontPrintSemicolon

    \KwIn{Initial coefficient vector $\boldsymbol{a}_0$, component bases $\{\mathcal{A}_k\}_{k=1}^d$, regularization parameters $\lambda_1,\lambda_2$}
    \KwOut{Optimized coefficient vector $\boldsymbol{a}^\star$}

    Initialize $\boldsymbol{a}\leftarrow\boldsymbol{a}_0$\;
    Identify the nonlinear index set $\mathcal A_{\mathrm{NL}}$\;

    \While{not converged}{
        Compute the KL divergence loss in \cref{eq:kl-divergence-loss} and its gradient\;

        Compute the penalized objective and its gradient using \cref{eq:elastic-net}\;

        Update $\boldsymbol{a}$ using an L-BFGS step\;
    }

    \Return{$\boldsymbol{a}^\star$}\;
\end{algorithm}

\section{Numerical Examples}\label{sec:examples}
To compare the robustness of different basis parameterizations, we consider five benchmark problems spanning six target densities. The hybrid Rosenbrock problem contributes two target configurations.
\begin{itemize}
    \item The five-dimensional hybrid Rosenbrock density (\cref{sec:example-rosenbrock}) tests nonlinear dependence under two choices of coupling strengths and permits exact reference sampling.
    \item The five-dimensional borehole inverse problem (\cref{sec:example-borehole}) tests parameter inference with an inexpensive nonlinear engineering model.
    \item The five-dimensional Lotka--Volterra inverse problem (\cref{sec:example-lotka-volterra}) tests inference of dynamical parameters and observation noise from time series, with an ordinary differential equation (ODE) solve at each likelihood evaluation.
    \item The ten-dimensional funnel distribution (\cref{sec:example-funnel}) tests whether the maps capture strong changes in conditional scale induced by a hierarchical parameter.
    \item The 26-dimensional thermal conductivity inverse problem (\cref{sec:example-random-field}) tests map construction in a higher-dimensional setting with repeated finite-element solves for a spatially varying conductivity field.
\end{itemize}
The targets span dimensions 5 to 26 and cover different dependence structures and forward-model costs.

\subsection{\texorpdfstring{Experimental Setup}{Experimental Setup}}\label{sec:experimental-setup}

We compare affine, diagonal, no-mixed, hyperbolic, total-order, and regularized total-order maps alongside two adaptive families, labeled ``Adaptive (cold start)'' and ``Adaptive (warm start)'' in the figures. The affine map uses the degree-one total-order basis, which coincides with the no-mixed basis at $p_{\max}=1$. It represents a shift and a lower-triangular linear transformation and induces a Gaussian approximation from the Gaussian reference. The same affine basis initializes the cold-started adaptive maps. Warm-started adaptive maps use the quadratic no-mixed basis, which coincides with the degree-two hyperbolic basis at $q=0.7$. This starting basis includes univariate quadratic terms and leaves mixed terms to adaptive enrichment. For targets with different coefficient caps, the comparison reflects differences in both the starting basis and the cap.

All eight map families use the $d$-dimensional standard Gaussian $\mathcal{N}(\boldsymbol{0},\boldsymbol{I}_d)$ as the reference distribution, with density $\rho$. The multivariate basis functions $\Psi_{\boldsymbol{\alpha}}$ are tensor products of univariate Hermite basis functions, each linearized outside the interval $[z^l,z^u]$ \cite{baptista2023}. The endpoints $z^l$ and $z^u$ are the 1st and 99th percentiles of the univariate standard normal distribution, respectively. All maps use the softplus rectifier $g(s)=\log(1+\exp(s))$.

The fixed nonlinear bases use degrees three or four on the lower-dimensional targets to include higher-order terms while keeping the total-order bases tractable. For the thermal conductivity problem, we limit the total-order basis to degree two to control the coefficient count in 26 dimensions. Sparse truncations allow us to test cubic terms on that target with a comparable or smaller basis (\cref{tab:basis-sizes}). The benchmark uses $q=0.7$ for hyperbolic truncation across targets and degrees. At $p_{\max}=3$, this setting gives the same basis as $q=0.9$, and $q=0.5$ gives the no-mixed basis.

We approximate the expectation in the KL objective $J(\boldsymbol{a})$ using $N$ equally weighted points from a centered Latin hypercube design in the Gaussian reference space. The main comparison comprises $6\times4\times8\times10=\num{1920}$ map fits across six targets (counting Rosenbrock~I and II separately), four quadrature sizes $N\in\{100,500,2500,7500\}$, eight map families, and ten independent fitting replications per target and size. Within each replication, the eight configurations share one design, which is held fixed throughout optimization and adaptive enrichment. The target and, where applicable, the observed data are held fixed across replications. Varying $N$ probes sensitivity to the quadrature size, while refitting across designs at fixed $N$ captures variability due to the choice of quadrature points.

We measure construction cost by the total number of target evaluations $N_{\mathrm{eval}}$. This count includes log-density and gradient calls from coefficient optimization, adaptive candidate scoring, and all refits. We obtain target gradients by forward-mode automatic differentiation for the first five targets and by a discrete adjoint for thermal conductivity (\ref{app:rf-discretization}). For that problem, a joint log-density and adjoint gradient evaluation counts once per new forward factorization. The work per call depends on the target and the quantity evaluated. We also record wall-clock fitting time, including adaptive candidate scoring and all refits. We start timing after constructing the initial map and quadrature design and stop before evaluating accuracy.
To measure approximation accuracy, we use the Bhattacharyya distance
\cite{bi2019a} between the normalized target density $\pi$ and the map-induced density $T_{\#}\rho$ from \cref{eq:pushforward},
\begin{equation}
    D_B(\pi, T_{\#}\rho)
    = -\log\left(
        \int_{\mathcal{D}_{\boldsymbol{\Theta}}}
        \sqrt{\pi(\boldsymbol{\theta})\,T_{\#}\rho(\boldsymbol{\theta})}
        \,\mathrm{d}\boldsymbol{\theta}
    \right).
\end{equation}
The distance is zero when the two densities coincide and increases
as their overlap decreases.
We estimate the Bhattacharyya distance by importance sampling with the map-induced density as the proposal \cite{olsen2007}. For each benchmark fit, we use eight independently scrambled Sobol' batches of $2^{13} = 8192$ reference points \cite{owen1997}. The evaluation points are independent of the fitting design and shared across map configurations within each replication. Reducing Monte Carlo error helps the boxplots reflect variability between fits and the rankings resolve differences in map accuracy. We exclude these target evaluations from $N_{\mathrm{eval}}$. \ref{app:bhattacharyya} describes the estimator and how we handle unknown normalizing constants.

The computations were performed on AMD Ryzen Threadripper 3970X processors with one CPU thread per fit. The maps were implemented in \texttt{TransportMaps.jl} \cite{transportmaps}, and the coefficients were fitted using L-BFGS \cite{liu1989} with a backtracking line search in \texttt{Optim.jl} \cite{Optim.jl-2018}. Fixed-basis fits and adaptive refits use the stopping tolerances in \cref{tab:optimization-settings}.
Adaptive enrichment starts after convergence of the initial affine or higher-degree fit. At each step, we try candidates in descending order of gradient magnitude and accept the first converged refit. Enrichment stops at the coefficient cap or when no candidate yields a converged refit. \Cref{tab:numerical-settings} gives the target-specific settings, and \cref{tab:basis-sizes} summarizes the fixed-basis sizes and adaptive coefficient caps.

\begin{table}[!htbp]
    \centering
    \renewcommand{\arraystretch}{1.25}
    \caption{
        Target-specific map settings. Each target uses the four quadrature sizes and ten replications described in \cref{sec:experimental-setup}. The affine baseline has $p_{\max}=1$. The last column gives the starting basis and cap on the total coefficient count for adaptive enrichment.
    }
    \label{tab:numerical-settings}
    \setlength{\tabcolsep}{4pt}
    \begin{tabular}{
            >{\raggedright\arraybackslash}p{0.22\textwidth}
            c
            >{\raggedright\arraybackslash}p{0.28\textwidth}
            c
            >{\raggedright\arraybackslash}p{0.31\textwidth}
        }
        \hline
        Target
         & $d$
         & Polynomial degree $p_{\max}$
         & $\lambda_1$
         & Adaptive starting basis and coefficient cap \\
        \hline

        Rosenbrock I
         & 5
         & 4
         & 0.02
         & Affine $\rightarrow 50$\newline
        No-mixed $(p_{\max}=2)\rightarrow 50$
        \\

        Rosenbrock II
         & 5
         & 4
         & 0.02
         & Affine $\rightarrow 50$\newline
        No-mixed $(p_{\max}=2)\rightarrow 50$
        \\

        Borehole
         & 5
         & 3
         & 0.02
         & Affine $\rightarrow 50$\newline
        No-mixed $(p_{\max}=2)\rightarrow 50$
        \\

        Lotka--Volterra
         & 5
         & 3
         & 0.02
         & Affine $\rightarrow 50$\newline
        No-mixed $(p_{\max}=2)\rightarrow 50$
        \\

        Funnel
         & 10
         & 4
         & 0.02
         & Affine $\rightarrow 100$\newline
        No-mixed $(p_{\max}=2)\rightarrow 200$
        \\

        Thermal conductivity
         & 26
         & 3 (2 for total-order maps)
         & 0.2
         & Affine $\rightarrow 500$\newline
        No-mixed $(p_{\max}=2)\rightarrow 800$
        \\

        \hline
    \end{tabular}
\end{table}

\begin{table}[!htbp]
    \centering
    \renewcommand{\arraystretch}{1.25}
    \caption{
        Optimization and regularization settings for the main benchmark. Here, $g_{\mathrm{tol}}$ denotes the tolerance on the gradient norm. The parameters $f_{\mathrm{abstol}}$ and $x_{\mathrm{abstol}}$ are the absolute tolerances on changes in the objective value and coefficient vector, respectively. Each coefficient optimization uses at most \num{1000} L-BFGS iterations. This bound applies separately to the initial fit and each adaptive refit.
    }
    \label{tab:optimization-settings}
    \setlength{\tabcolsep}{5pt}
    \begin{tabular}{
            p{0.25\textwidth}
            c
            c
            c
            c
            p{0.3\textwidth}
        }
        \hline
        Map construction
         & $g_{\mathrm{tol}}$
         & $f_{\mathrm{abstol}}$
         & $x_{\mathrm{abstol}}$
         & Iteration bound
         & Regularization parameters                        \\
        \hline

        Fixed basis
         & $10^{-4}$
         & $10^{-6}$
         & $10^{-6}$
         & \num{1000}
         & None                                             \\

        Regularized total-order
         & $10^{-4}$
         & $10^{-6}$
         & $10^{-6}$
         & \num{1000}
         & $\lambda_1$ (see \cref{tab:numerical-settings}),
        $\lambda_2 = 0.1 \lambda_1$,
        $\varepsilon=10^{-5}$                               \\

        Adaptive enrichment
         & $10^{-4}$
         & $10^{-6}$
         & $10^{-6}$
         & \num{1000}
         & None                                           \\

        \hline
    \end{tabular}
\end{table}

\begin{table}[!htbp]
    \centering
    \renewcommand{\arraystretch}{1.25}
    \caption{Basis sizes for fixed-basis maps and coefficient caps for adaptive maps. Counts are totals across all map components and include terms with coefficients shrunk by regularization.}
    \label{tab:basis-sizes}
    \small
    \begin{tabular}{@{}lcccccc@{}}
        \hline
        \noalign{\vskip 3pt}
        Map family & \shortstack{Rosenbrock\\I} & \shortstack{Rosenbrock\\II} & Borehole & Lotka--Volterra & Funnel & \shortstack{Thermal\\conductivity} \\
        \hline
        Affine                 & 20  & 20  & 20  & 20  & 65         & 377        \\
        Diagonal               & 25  & 25  & 20  & 20  & 50         & 104        \\
        No-mixed               & 65  & 65  & 50  & 50  & 230        & \num{1079} \\
        Hyperbolic ($q=0.7$)   & 125 & 125 & 70  & 70  & 725        & \num{4004} \\
        Total-order            & 251 & 251 & 125 & 125 & \num{3002} & \num{3653} \\
        Regularized total-order & 251 & 251 & 125 & 125 & \num{3002} & \num{3653} \\
        \hline
        Adaptive (cold start)  & 50  & 50  & 50  & 50  & 100        & 500        \\
        Adaptive (warm start)  & 50  & 50  & 50  & 50  & 200        & 800        \\
        \hline
    \end{tabular}
\end{table}

\paragraph{Regularization sensitivity}

For the main benchmark, we selected the target-specific values of $\lambda_1$ in \cref{tab:numerical-settings} based on a small set of preliminary runs. We set $\lambda_2 = 0.1\lambda_1$ and $\varepsilon = 10^{-5}$ for all targets and held these settings fixed across quadrature sizes and replications for each target. In a separate study, we then assessed the sensitivity of map accuracy to all three parameters in \cref{sec:regularization-sensitivity}.
The study uses total-order maps for all six targets, with the same maximum polynomial degree as the total-order maps in the main benchmark. The degree is $p_{\max}=4$ for Rosenbrock~I and II and the funnel, $p_{\max}=3$ for borehole and Lotka--Volterra, and $p_{\max}=2$ for the thermal conductivity problem.
At both $N=500$ and $N=2500$, the ten penalty settings share the same centered Latin hypercube design within each of ten independent fitting replications.

At $\varepsilon=10^{-5}$, we cross $\lambda_1\in\{0.02,0.2,2.0\}$ with $\lambda_2\in\{0.002,0.02\}$ and add the pairs $(0.002,0.0002)$ and $(0.02,0)$.
With $(\lambda_1,\lambda_2)$ fixed at $(0.02,0.002)$, we also test $\varepsilon=10^{-7}$ and $10^{-3}$.
In total, the sensitivity study comprises $6 \times 2 \times 10 \times 10 = \num{1200}$ regularized map fits and uses \num{120} matched unregularized fits from the main benchmark as baselines.
Within each replication, we score all maps on the same eight independently scrambled Sobol' batches of $2^{13}$ held-out reference points.
For each target with an unknown normalizing constant, we use one estimate for all settings and the baseline, obtained from independent draws as described in \ref{app:bhattacharyya}.

\subsection{Benchmark Problems}\label{sec:benchmark-problems}

\subsubsection{Hybrid Rosenbrock}\label{sec:example-rosenbrock}

The hybrid Rosenbrock density is a five-dimensional analytical benchmark with strong nonlinear dependencies \cite{pagani2022}. Its PDF is defined by
\begin{equation}
    \pi(\boldsymbol{\theta})
    \propto
    \exp\left[
        -a_{\mathrm{R}}(\theta_1-\mu)^2
        -
        \sum_{j=1}^{n_2}
        b_{j,1}
        \left(
            \theta_{j,1}-\theta_1^2
        \right)^2
        -
        \sum_{j=1}^{n_2}
        \sum_{i=2}^{n_1}
        b_{j,i}
        \left(
            \theta_{j,i}-\theta_{j,i-1}^2
        \right)^2
    \right].
    \label{eq:hybrid-rosenbrock}
\end{equation}
Here, $\theta_1$ is the common root variable, and
$\{\theta_{j,i}\}_{i=1}^{n_1}$ denotes the $j$th Rosenbrock branch. The total dimension is $d=1+n_1n_2$.
The density has a known closed-form expression, and exact sampling provides a reference for comparison. We consider two configurations with $d=5$.
\begin{align}
    \text{Configuration I:}\qquad
     & \mu=0.5,\qquad
    a_{\mathrm{R}}=3,\qquad
    \boldsymbol{B}
    =
    \begin{bmatrix}
        2 & 2 \\
        2 & 2
    \end{bmatrix},
    \nonumber         \\
    \text{Configuration II:}\qquad
     & \mu=0.1,\qquad
    a_{\mathrm{R}}=2,\qquad
    \boldsymbol{B}
    =
    \begin{bmatrix}
        1   & 0.1  \\
        0.1 & 0.01
    \end{bmatrix}.
    \label{eq:hybrid-rosenbrock-configurations}
\end{align}
The two configurations differ in the degree of nonlinearity and the strength of the coupling between variables.

\subsubsection{Borehole Function}\label{sec:example-borehole}

We formulate the borehole benchmark from uncertainty quantification and sensitivity analysis \cite{harper1983} as a five-dimensional Bayesian inverse problem. Its forward model predicts the flux $Q$ through a borehole.
\begin{equation}
    \mathcal{M}^{\mathsf{Bore}}(\boldsymbol{\theta})
    =
    Q
    =
    \frac{2\pi T_u(H_u-H_l)}
    {
        \ln(r_{\mathrm{inf}}/r_w)
        \left[
            1
            +
            \frac{2LT_u}
            {
                \ln(r_{\mathrm{inf}}/r_w)r_w^2K_w
            }
            +
            \frac{T_u}{T_l}
            \right]
    }.
    \label{eq:borehole}
\end{equation}
The model depends on geometric and hydraulic parameters, which are summarized
in \cref{tab:borehole-parameters}. The uncertain parameter vector is
\[
    \boldsymbol{\theta}
    =
    (r_w,H_u,H_l,L,K_w)^\top
    \in\mathbb{R}^{5},
\]
whereas $r_{\mathrm{inf}}$, $T_u$, and $T_l$ are fixed according to
\cref{tab:borehole-parameters}.
Three noisy flux observations are generated as
\begin{equation}
    D_j
    =
    Q_{\mathrm{true}}
    +
    \varepsilon_{\mathrm{obs},j},
    \qquad
    \varepsilon_{\mathrm{obs},j}
    \sim
    \mathcal{N}(0,\sigma_{\mathrm{data}}^2),
    \qquad
    \sigma_{\mathrm{data}}=0.5,
    \quad
    j=1,\ldots,3.
    \label{eq:borehole-observations}
\end{equation}
Under the Gaussian observation model, the likelihood is
\begin{equation}
    \mathcal{L}(\boldsymbol{D}|\boldsymbol{\theta})
    =
    \prod_{j=1}^{3}
    \mathcal{N}\!\left(
    D_j
    \mid
    \mathcal{M}^{\mathsf{Bore}}(\boldsymbol{\theta}),
    \sigma_{\mathrm{data}}^2
    \right).
    \label{eq:borehole-likelihood}
\end{equation}
To improve conditioning, we use isoprobabilistic transformations to perform inference in an unconstrained space with independent standard Gaussian priors. We report the results in the physical parameter space after applying the inverse transformation.

\begin{table}[htbp]
    \centering
    \caption{Borehole model parameters, units, and prior assumptions.}
    \label{tab:borehole-parameters}
    \renewcommand{\arraystretch}{1.25}
    \setlength{\tabcolsep}{6pt}
    \begin{tabular}{p{0.10\textwidth}p{0.38\textwidth}p{0.34\textwidth}p{0.06\textwidth}}
        \hline
        {Symbol} & {Description}                        & {Prior / Value}                                       & {Units}                   \\
        \hline
        $r_w$    & Borehole radius                      & $\ln r_w \sim \mathcal{N}(\ln(0.1),\,0.2^2)$          & \si{\metre}               \\
        $H_u$    & Potentiometric head in upper aquifer & $\ln H_u \sim \mathcal{N}(\ln(\num{1050}),\,0.05^2)$  & \si{\metre}               \\
        $H_l$    & Potentiometric head in lower aquifer & $\ln H_l \sim \mathcal{N}(\ln(\num{760}),\,0.05^2)$   & \si{\metre}               \\
        $L$      & Borehole length                      & $\ln L \sim \mathcal{N}(\ln(\num{1400}),\,0.05^2)$    & \si{\metre}               \\
        $K_w$    & Borehole hydraulic conductivity      & $\ln K_w \sim \mathcal{N}(\ln(\num{11000}),\,0.05^2)$ & \si{\metre\per\yr}        \\
        $r_{\mathrm{inf}}$      & Radius of influence                  & $r_{\mathrm{inf}} = \num{250}$                                       & \si{\metre}               \\
        $T_u$    & Upper aquifer transmissivity         & $T_u = \num{69000}$                                   & \si{\square\metre\per\yr} \\
        $T_l$    & Lower aquifer transmissivity         & $T_l = \num{67}$                                      & \si{\square\metre\per\yr} \\
        \hline
    \end{tabular}
\end{table}

\subsubsection{Lotka--Volterra System}\label{sec:example-lotka-volterra}

The Lotka--Volterra problem is a five-dimensional Bayesian inverse problem
for a nonlinear predator--prey system \cite{lotka1926,volterra1928}. Its
forward model is defined by the coupled ordinary differential equations
\begin{equation}
    \begin{aligned}
        \frac{\mathrm{d}x}{\mathrm{d}t}
         & =
        \alpha_{\mathrm{prey}} x(t)-\beta x(t)y(t), \\
        \frac{\mathrm{d}y}{\mathrm{d}t}
         & =
        \delta x(t)y(t)-\gamma y(t),
    \end{aligned}
    \label{eq:lotka-volterra}
\end{equation}
where $x(t)$ and $y(t)$ denote the prey and predator populations,
respectively. The parameters $\alpha_{\mathrm{prey}}$, $\beta$, $\gamma$, and $\delta$
govern the population dynamics. \Cref{tab:lotka-volterra-parameters} summarizes their priors.

The forward model returns the population histories at $n_t=21$ observation times
\[
    \mathcal{M}^{\mathsf{LV}}(\boldsymbol{\theta})
    =
    \left\{
    x(t_{\mathrm{obs}}),
    y(t_{\mathrm{obs}})
    \right\},
    \qquad
    t_{\mathrm{obs}}
    =
    \{0,0.5,1.0,\ldots,10.0\}.
\]
The uncertain parameter vector is
\[
    \boldsymbol{\theta}
    =
    (\alpha_{\mathrm{prey}},\beta,\gamma,\delta,\sigma)^\top,
\]
where $\sigma$ denotes the unknown observation-noise standard deviation. For
noisy observations of both populations, we use the Gaussian likelihood
\begin{equation}
    \mathcal{L}(\boldsymbol{D}|\boldsymbol{\theta})
    =
    \prod_{i=1}^{2n_t}
    \mathcal{N}\!\left(
    D_i
    \mid
    \mathcal{M}^{\mathsf{LV}}_i(\boldsymbol{\theta}),
    \sigma^2
    \right).
    \label{eq:lotka-volterra-likelihood}
\end{equation}
We solve the ODE system with the Tsitouras 5/4 method \cite{tsitouras2011}. We use the implementation in \texttt{DifferentialEquations.jl} \cite{DifferentialEquations.jl-2017}. We perform inference in coordinates obtained by transforming the prior variables into independent standard Gaussian variables.


\begin{table}[htbp]
    \centering
    \renewcommand{\arraystretch}{1.25}
    \caption{Lotka--Volterra model parameters, units, and prior assumptions.}
    \label{tab:lotka-volterra-parameters}
    \setlength{\tabcolsep}{6pt}
    \begin{tabular}{p{0.10\textwidth}p{0.25\textwidth}p{0.35\textwidth}p{0.14\textwidth}}
        \hline
        {Symbol} & {Description}               & {Prior / Value}                                   & {Units}              \\
        \hline
        $\alpha_{\mathrm{prey}}$ & Prey birth rate             & $\ln \alpha_{\mathrm{prey}} \sim \mathcal{N}(\ln(1.2),\,0.35^2)$  & \si{\per\tu}         \\
        $\beta$  & Predation rate              & $\ln \beta \sim \mathcal{N}(\ln(0.08),\,0.35^2)$  & \si{\per\pop\per\tu} \\
        $\gamma$ & Predator death rate         & $\ln \gamma \sim \mathcal{N}(\ln(1.0),\,0.35^2)$  & \si{\per\tu}         \\
        $\delta$ & Predator efficiency         & $\ln \delta \sim \mathcal{N}(\ln(0.06),\,0.35^2)$ & \si{\per\pop\per\tu} \\
        $\sigma$ & Observation noise std.      & $\sigma \sim \mathrm{InvGamma}(3,4)$              & \si{\pop}            \\
        $x_0$    & Initial prey population     & $x_0 = \num{30}$                                  & \si{\pop}            \\
        $y_0$    & Initial predator population & $y_0 = \num{4}$                                   & \si{\pop}            \\
        \hline
    \end{tabular}
\end{table}

\subsubsection{Funnel Distribution}\label{sec:example-funnel}

The funnel distribution is a ten-dimensional analytical benchmark with a
hierarchical dependency structure \cite{neal2003,wu2025a}. We write the parameter vector as
\[
    \boldsymbol{\theta}
    =
    (\theta_1,\ldots,\theta_{9}, \nu)^\top
    \in
    \mathbb{R}^{10}.
\]
The target density is specified hierarchically by
\begin{equation}
    \nu
    \sim
    \mathcal{N}(0,3),
    \qquad
    \theta_i
    |
    \nu
    \sim
    \mathcal{N}(0,e^{\nu}),
    \quad
    i=1,\ldots,9.
    \label{eq:funnel-hierarchy}
\end{equation}
Equivalently, its joint density is
\begin{equation}
    \pi(\boldsymbol{\theta})
    =
    \left[
        \prod_{i=1}^{9}
        \mathcal{N}\!\left(
        \theta_i
        |
        0,e^{\nu}
        \right)
        \right]
    \mathcal{N}\!\left(
    \nu
    \mid
    0,3
    \right).
    \label{eq:funnel-density}
\end{equation}
The conditional scale of the first nine variables depends exponentially on
$\nu$, producing the characteristic funnel-shaped geometry.

{
\subsubsection{Thermal Conductivity Inverse Problem}\label{sec:example-random-field}

The final benchmark is a $26$-dimensional Bayesian inverse problem in
which we infer the spatially varying thermal conductivity $k_M$ from steady-state
temperature measurements for two prescribed heat sources.
We use a Karhunen--Lo\`eve expansion (KLE) to represent the random field with finitely many parameters \cite{spanos1989,ghanem1991}.
\citet{elmoselhy2012,uribe2020} study related inverse problems with random fields represented by a KLE.

For each source $F_r$, $r=1,2$, the temperature field $u_r$ on the unit square
$\Omega=[0,1]^2$ satisfies
\begin{equation}
    -\nabla\cdot\bigl(k_M(\boldsymbol{x};\boldsymbol{\theta})
    \nabla u_r(\boldsymbol{x};\boldsymbol{\theta})\bigr)
    =F_r(\boldsymbol{x}) \quad \text{in } \Omega,
    \qquad
    u_r=0 \quad \text{on } \partial\Omega.
    \label{eq:heat-equation}
\end{equation}
The two controlled experiments use a uniform heat source $F_1(\boldsymbol{x})=1$ and an asymmetric heat source $F_2(\boldsymbol{x})=144x_1(1-x_1)^2x_2^2(1-x_2)$. Each source delivers a total power of one over $\Omega$. \Cref{fig:random-field-setup} shows the source profiles and sensor layout.

\begin{figure}[htbp]
    \centering
    \includegraphics{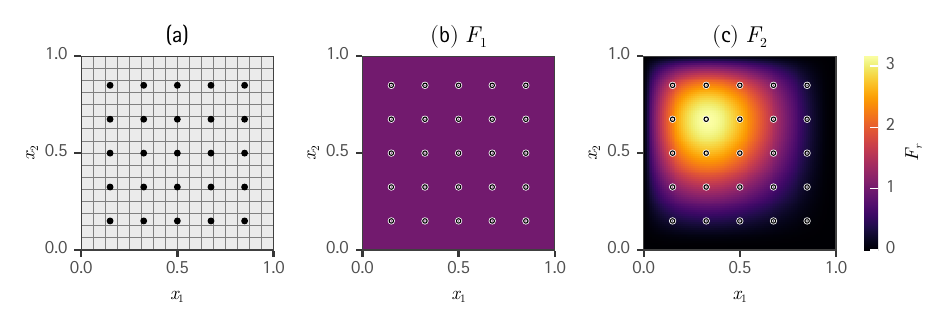}
    \caption{Thermal conductivity benchmark. \textbf{(a)} The
    $16\times16$ finite-element mesh and the $5\times5$ sensor grid.
    \textbf{(b)} Uniform heat source $F_1$.
    \textbf{(c)} Asymmetric heat source $F_2$.}
    \label{fig:random-field-setup}
\end{figure}

We model the conductivity $k_M$ as a lognormal field. Its spatial
fluctuations on the log scale are generated by a zero-mean Gaussian
field $G$ with isotropic squared-exponential covariance
\begin{equation}
    C_G(\boldsymbol{x},\boldsymbol{x}')
    = \sigma_G^2 \exp\!\left[
        -\frac{\lVert\boldsymbol{x}-\boldsymbol{x}'\rVert_2^2}
              {2\ell_{\mathrm{corr}}^2}
    \right],
    \qquad \boldsymbol{x},\boldsymbol{x}'\in\Omega,
    \label{eq:rf-covariance}
\end{equation}
where $\sigma_G$ is the standard deviation of $G$ and
$\ell_{\mathrm{corr}}$ is the correlation length.

We represent $G$ with a truncated KLE \cite{ghanem1991}.
The covariance kernel $C_G$ determines the spatial modes. We compute
the eigenvalues $\Lambda_j$ and corresponding orthonormal eigenfunctions
$\phi_j$ by solving the Fredholm eigenvalue problem
\begin{equation}
    \int_{\Omega} C_G(\boldsymbol{x},\boldsymbol{x}')
        \phi_j(\boldsymbol{x}')\,\mathrm{d}\boldsymbol{x}'
    = \Lambda_j\phi_j(\boldsymbol{x}),
    \qquad
    \int_{\Omega} \phi_i(\boldsymbol{x})\phi_j(\boldsymbol{x})
        \,\mathrm{d}\boldsymbol{x}
    = \delta_{ij}.
    \label{eq:rf-kle-eigenproblem}
\end{equation}
Retaining the $M$ modes with the largest eigenvalues gives the approximation
\begin{equation}
    \widehat G_M(\boldsymbol{x};\boldsymbol{\xi})
    = \sum_{j=1}^{M}\sqrt{\Lambda_j}\,
        \phi_j(\boldsymbol{x})\,\xi_j,
    \label{eq:rf-kle}
\end{equation}
where $\boldsymbol{\xi}=(\xi_1,\ldots,\xi_M)^\top$ and the $\xi_j$
are independent standard-normal random variables. We choose $M=25$
based on the retained prior field variance.
\ref{app:rf-discretization} describes the numerical solution of the
eigenvalue problem and the variance-retention analysis that led to the chosen $M$.

From the sensor temperatures, we infer the KLE coefficients $\boldsymbol{\xi}$ and the scalar $\bar{k}$ that sets the mean conductivity. The parameter vector and its prior are
\[
    \boldsymbol{\theta}
    = (\theta_1,\xi_1,\ldots,\xi_M)^\top
    \sim \mathcal{N}(\boldsymbol{0},\boldsymbol{I}_{26}),
    \qquad
    \ln\bar{k} = \ln\bar{k}_0 + s_{\bar{k}}\theta_1,
\]
where $\bar{k}_0$ is the prior median of $\bar{k}$ and $s_{\bar{k}}$
is the prior standard deviation of $\ln\bar{k}$.
\Cref{tab:random-field-settings} lists the prior and observation-noise
parameters.

We obtain the conductivity by transforming the log field.
\begin{equation}
    k_M(\boldsymbol{x};\boldsymbol{\theta})
    = \bar{k}\exp\!\left[
        \widehat G_M(\boldsymbol{x};\boldsymbol{\xi})
        - \tfrac12 v_M(\boldsymbol{x})
    \right],
    \qquad
    v_M(\boldsymbol{x})
    = \sum_{j=1}^{M}\Lambda_j\phi_j(\boldsymbol{x})^2,
    \label{eq:rf-conductivity}
\end{equation}
where $v_M$ is the pointwise variance of $\widehat G_M$. \ref{app:rf-discretization} explains the variance correction.

For the solution, \cref{eq:heat-equation} is discretized using continuous bilinear finite elements in the Julia framework Ferrite \cite{ferritejl}. We use a uniform $16\times16$ mesh (\cref{fig:random-field-setup}) and four Gauss points per element for assembly. For each $\boldsymbol{\theta}$, both sources share the stiffness matrix $K(\boldsymbol{\theta})$, so we reuse the same Cholesky factorization for both solves. The observation matrix $H$ interpolates the nodal temperature vector $\boldsymbol{u}_r$ for each source at the same $5\times5$ grid of interior sensors on $[0.15,0.85]^2$.
The forward model
$\mathcal{M}^{\mathsf{RF}}(\boldsymbol{\theta})\in\mathbb{R}^{50}$
concatenates $H\boldsymbol{u}_1$ and $H\boldsymbol{u}_2$.

To avoid the \emph{inverse crime} of using the same discretized forward
model for data generation and inference \cite{kaipio2007}, we generate
synthetic data $\boldsymbol{D}$ on a $32\times32$ mesh with
$\bar{k}_{\mathrm{true}}=1$ and a fixed prior draw of 50
KLE coefficients. The inference model uses 25 modes on
the $16\times16$ mesh.
We add independent, zero-mean Gaussian noise to the 50 sensor temperatures.
We set the noise standard deviation $\sigma_{\mathrm{data}}$ to $1\%$ of the maximum absolute sensor temperature predicted on the inference mesh for the uniform source at $\boldsymbol{\theta}=\boldsymbol{0}$ and hold it fixed during inference. The resulting likelihood is
\[
    \mathcal{L}(\boldsymbol{D}|\boldsymbol{\theta})
    =\prod_{i=1}^{50}\mathcal{N}\!\left(
        D_i\mid\mathcal{M}^{\mathsf{RF}}_i(\boldsymbol{\theta}),
        \sigma_{\mathrm{data}}^2
    \right).
\]
The gradient of the log-likelihood is evaluated with one discrete adjoint
solve per source, reusing the forward Cholesky factorization.
The adjoint equations are given in \ref{app:rf-discretization}.

Different conductivity fields can produce similar temperatures at the sensor locations. The two heat sources probe the field in different ways, and the observations may provide little information about some combinations of KLE coefficients. This motivates testing whether a sparse map can capture the dominant departures from a Gaussian approximation with relatively few higher-order terms.

\begin{table}[htbp]
    \centering
    \renewcommand{\arraystretch}{1.25}
    \caption{Prior and observation-noise parameters for the thermal conductivity inverse problem.}
    \label{tab:random-field-settings}
    \begin{tabular}{@{}lll@{}}
        \hline
        Symbol & Description & Value \\
        \hline
        $\sigma_G$ & Standard deviation of $G$ & $0.6$ \\
        $\ell_{\mathrm{corr}}$ & Correlation length of $G$ & $0.2$ \\
        $\bar{k}_0$ & Prior median of $\bar{k}$ & $1$ \\
        $s_{\bar{k}}$ & Prior standard deviation of $\ln\bar{k}$ & $0.35$ \\
        $\sigma_{\mathrm{data}}$ & Observation-noise standard deviation & $\approx 8.8276\times10^{-4}$ \\
        \hline
    \end{tabular}
\end{table}

\ref{app:rf-results} presents the synthetic data used for inference, the inferred conductivity field, and the predicted temperature fields. It also compares the transport-map posterior with the TMCMC reference.
}

\subsection{Results}\label{sec:results}

First, map families are compared across targets at each quadrature size. For each target, we then examine the distances and fitting costs across replications. Finally, we assess sensitivity to the regularization parameters.

\subsubsection{\texorpdfstring{Aggregated Results}{Aggregated Results}}\label{sec:ranking}

We use the rankings to assess the robustness of each map family across benchmark problems and independent fitting replications. The aim is to identify families that are consistently among the best for accuracy or cost. Following \citet{lüthen2021}, we report how often each family comes within specified factors of the case minimum. A comparison case fixes the target, quadrature size, and fitting replication, so all eight families use the same fitting design. We find the smallest available Bhattacharyya distance $D_B^*$ and evaluation count $N_{\mathrm{eval}}^*$ separately across families. The two minima can therefore come from different maps. We pool the comparisons separately for each quadrature size, with ten cases from each of the six targets, giving 60 cases per family and size.

The first segment of each bar shows the share of cases in which the family attains the minimum. The next segment adds cases below twice the minimum, and the last adds cases below five times the minimum. The end of each segment therefore gives a cumulative share. Ties count for every family that attains the minimum.

\begin{figure}[htbp]
    \centering
    \includegraphics{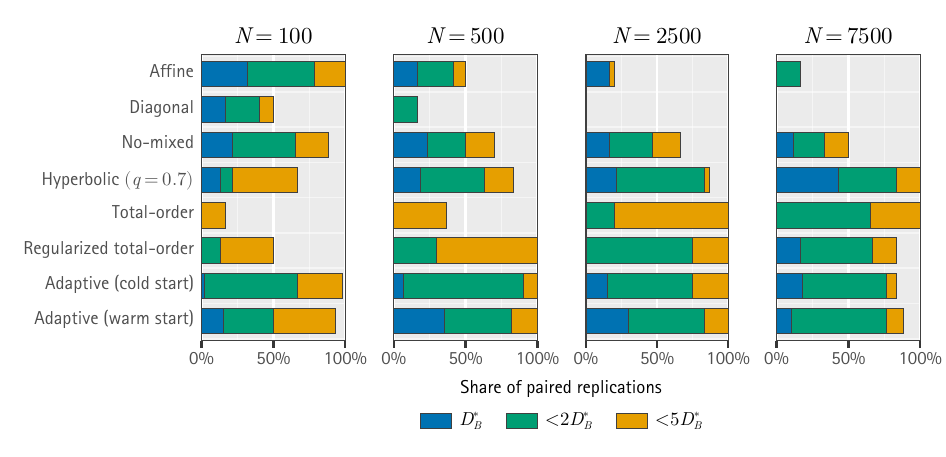}
    \caption{Accuracy comparison by quadrature size. The stacked bars show the shares of paired replications in which each family attains $D_B^*$ or has a Bhattacharyya distance below $2D_B^*$ or $5D_B^*$. Each successive bar segment adds the replications that meet the wider threshold.}\label{fig:ranking-bhattacharyya}
\end{figure}

At the smallest quadrature size, the affine map provides the most robust accuracy (\cref{fig:ranking-bhattacharyya}). At $N=100$, it attains the minimum distance in 19 cases and falls below twice the minimum in 28 additional cases, giving a cumulative share of $78\%$. The final segment adds the remaining 13 cases below five times the minimum. The affine basis can capture linear dependence with relatively few coefficients, which makes it competitive on a small quadrature design. As $N$ increases, maps with more terms can make better use of their greater expressiveness. The affine share below twice the minimum drops to 10 of 60 cases at the two largest sizes. No-mixed maps have a higher share than affine maps at every size above $N=100$. Hyperbolic truncation gains further ground, reaching the same threshold in 50 of 60 cases at both $N=2500$ and $N=7500$.

Regularization improves the total-order maps most clearly at the smaller and intermediate quadrature sizes, with a larger share of cases below twice the minimum. Both variants use the same basis on each target, so the difference comes from how the coefficients are fitted. At $N=7500$, the two variants have nearly identical shares below twice the minimum. The unregularized map stays below five times the minimum in all 60 cases, compared with 50 for the regularized map. Thus, the broader robustness advantage of regularization diminishes at the largest quadrature size.

Both cold- and warm-started adaptive maps are robust across the full range of quadrature sizes. Each stays below five times the minimum in at least 50 of 60 cases at every size and in all cases at the two intermediate sizes. These aggregate trends summarize performance across targets and replications. \Cref{sec:problem-specific-results} shows how the accuracy gains and their cost vary by problem.

\begin{figure}[htbp]
    \centering
    \includegraphics{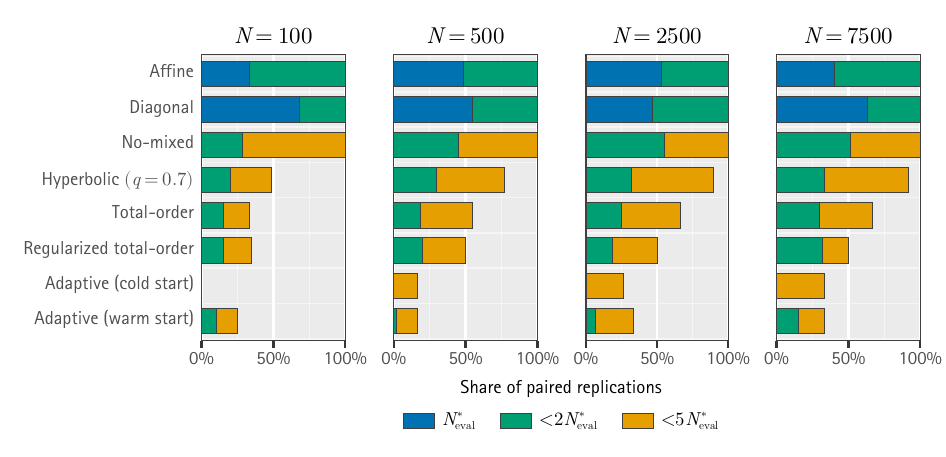}
    \caption{Construction-cost comparison by quadrature size. The stacked bars show the shares of paired replications in which each family attains $N_{\mathrm{eval}}^*$ or uses fewer than $2N_{\mathrm{eval}}^*$ or $5N_{\mathrm{eval}}^*$ target evaluations. Each successive bar segment adds the replications that meet the wider threshold.}\label{fig:ranking-calls}
\end{figure}

The affine and diagonal maps stay below twice the minimum construction cost in all cases (\cref{fig:ranking-calls}). The affine map has a smaller distance than the diagonal map in 171 of the 240 paired cases. Its median paired cost is only $1.02$ times the diagonal cost. No-mixed maps stay below five times the minimum cost throughout the benchmark. Each adaptive family meets that threshold in at most one-third of the cases at any quadrature size.

\begin{figure}[!htb]
    \centering
    \includegraphics{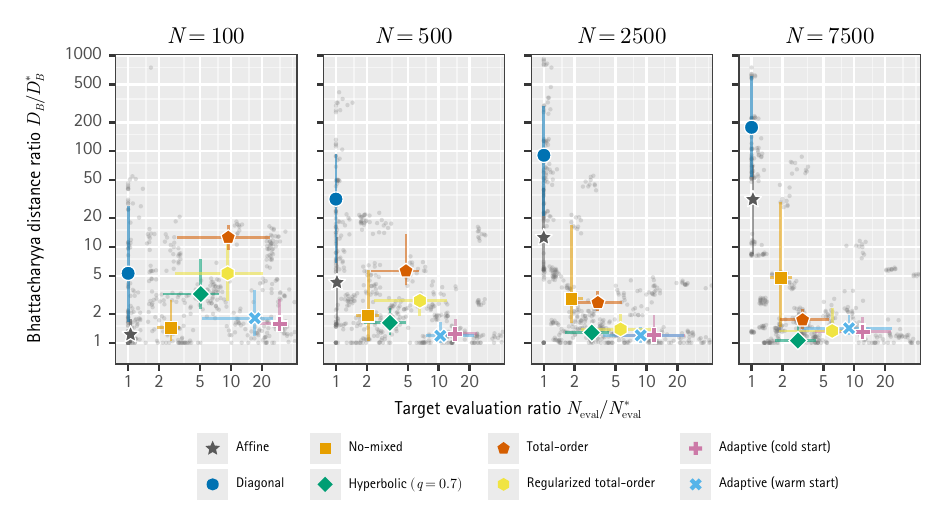}
    \caption{Aggregated accuracy--cost trade-off. The axes show the Bhattacharyya distance ratio $D_B/D_B^*$ and the target evaluation ratio $N_{\mathrm{eval}}/N_{\mathrm{eval}}^*$. Each denominator is the minimum observed value of that metric among fits with both metrics available for the same target, quadrature size, and replication. Gray points represent individual fits. Colored markers and bars give the family medians and interquartile ranges across targets and replications at each quadrature size.}\label{fig:ranking-tradeoff}
\end{figure}

Finally, we also consider the dependency between accuracy and cost. In \cref{fig:ranking-tradeoff}, points near the lower left combine low fitting cost with a small Bhattacharyya distance relative to the respective minima in each case. The markers indicate the median ratios. The horizontal and vertical bars span the middle half of the ratios for cost and distance, respectively. Their lengths show how much results vary across targets and replications.

Affine maps achieve smaller distances than diagonal maps at a similar cost. Their relative accuracy declines on larger quadrature designs as maps with more terms make better use of their flexibility (\cref{tab:basis-sizes}). Both adaptive families stay close to the minimum distance across quadrature sizes, with higher and more variable fitting costs. As the quadrature size increases, the marker for hyperbolic truncation moves toward the lower left. On the larger designs, hyperbolic maps approach the accuracy of adaptive maps at substantially lower fitting costs. Regularization reduces the median distance relative to the unregularized total-order map. The two variants have comparable median fitting costs on the smallest design, and the regularized map costs more to fit on the larger designs.

\subsubsection{\texorpdfstring{Problem-Specific Results}{Problem-Specific Results}}\label{sec:problem-specific-results}

\begin{figure}[htbp]
    \centering
    \includegraphics{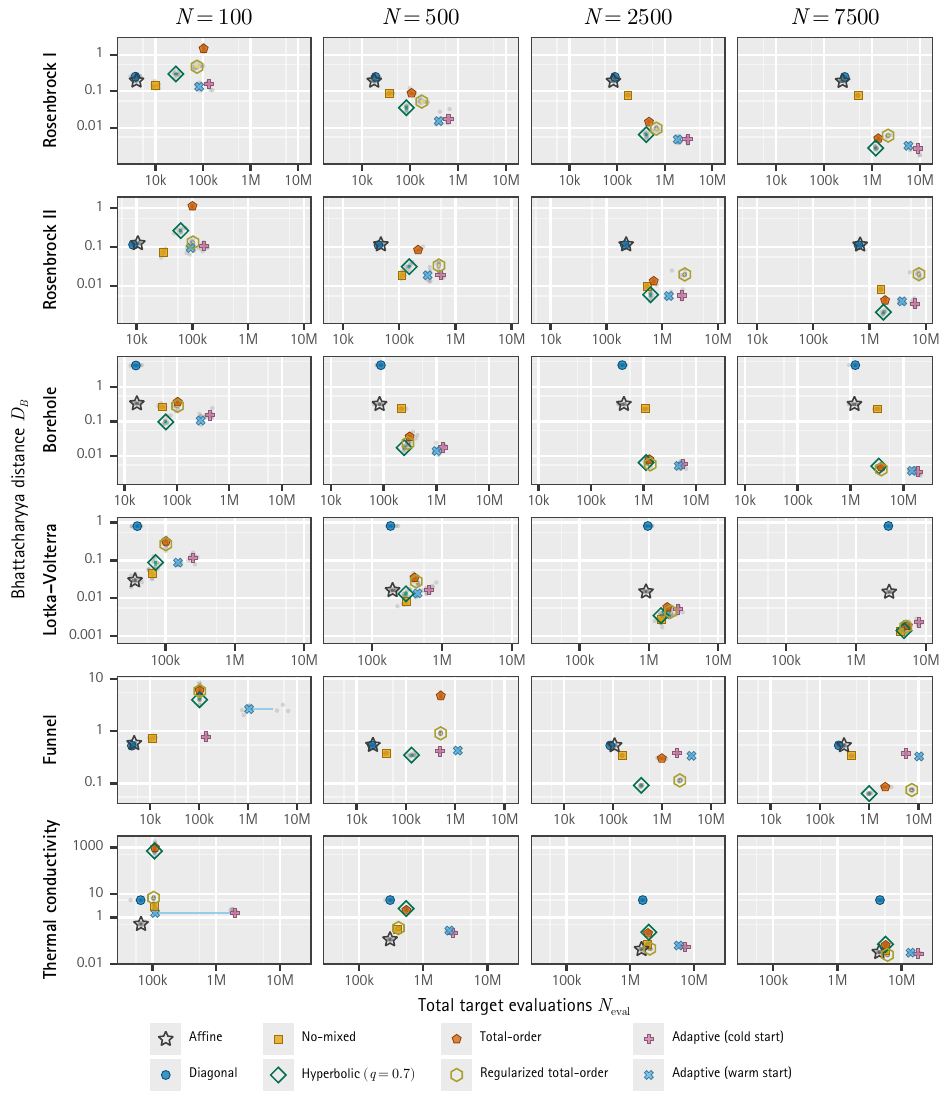}
    \caption{Bhattacharyya distance and total target evaluations by target and quadrature size. Gray points show the individual fits within the plotted range. Colored markers and bars give the medians and interquartile ranges across replications for each map family.}\label{fig:benchmark-tradeoff-by-problem}
\end{figure}

\begin{figure}[!htbp]
    \centering
    \includegraphics{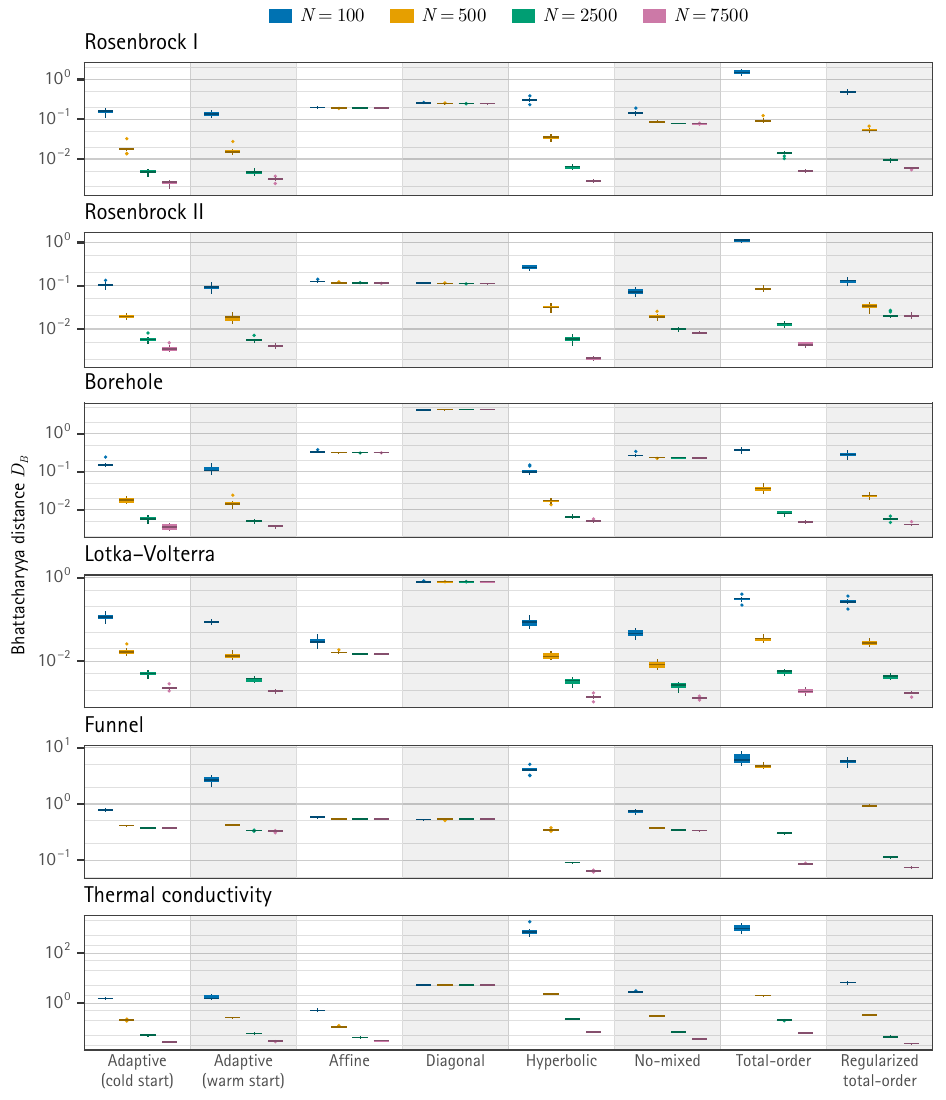}
    \caption{Bhattacharyya distances by map construction and quadrature size $N$ for the six benchmark targets.
    Each box summarizes ten fitting replications. Panels use logarithmic vertical axes with target-specific limits.
    The hyperbolic maps use $q=0.7$. \Cref{tab:numerical-settings} gives the polynomial degrees and adaptive coefficient caps.}
    \label{fig:benchmark-quadrature-boxplots}
\end{figure}

\Cref{fig:benchmark-tradeoff-by-problem} shows how the trade-off between accuracy and fitting cost differs across targets. \Cref{fig:benchmark-quadrature-boxplots} shows how accuracy varies across fitting replications. Between the smallest and largest quadrature designs, median distances fall for nearly every target--family combination, and most boxes narrow.

For both Rosenbrock targets, the distances for affine and diagonal maps change little as the quadrature size increases. The unregularized total-order maps improve substantially. At the largest size, hyperbolic truncation nearly matches the median accuracy of cold-started adaptation for Rosenbrock~I and achieves better accuracy for Rosenbrock~II. It uses substantially fewer evaluations for both targets.

For borehole, cold-started adaptation achieves the smallest median distance at the largest quadrature size, and hyperbolic truncation comes close at a fraction of the cost. For Lotka--Volterra, the no-mixed map improves as the quadrature size increases. At the largest size, it achieves the smallest median distance and costs less to fit than either adaptive family.

For the funnel, the boxes for hyperbolic truncation shift downward as the quadrature size increases and are narrowest on the largest design. At that size, the hyperbolic map gives a smaller median distance at a lower cost than the unregularized total-order map. The distances for adaptive maps change little between the two largest designs even as fitting costs continue to rise.

For thermal conductivity, the affine map gives the smallest median distance on the smallest design. The regularized quadratic map improves as the quadrature size increases. On the largest design, it achieves the smallest median distance for this target (\cref{fig:benchmark-quadrature-boxplots}) at a fitting cost comparable to that of the unregularized quadratic map (\cref{fig:benchmark-tradeoff-by-problem}). The affine map remains competitive at a lower cost. \ref{app:rf-results} uses a representative fit of the regularized quadratic map on the largest design to illustrate the posterior and the predicted fields.

\begin{figure}[!htbp]
    \centering
    \includegraphics{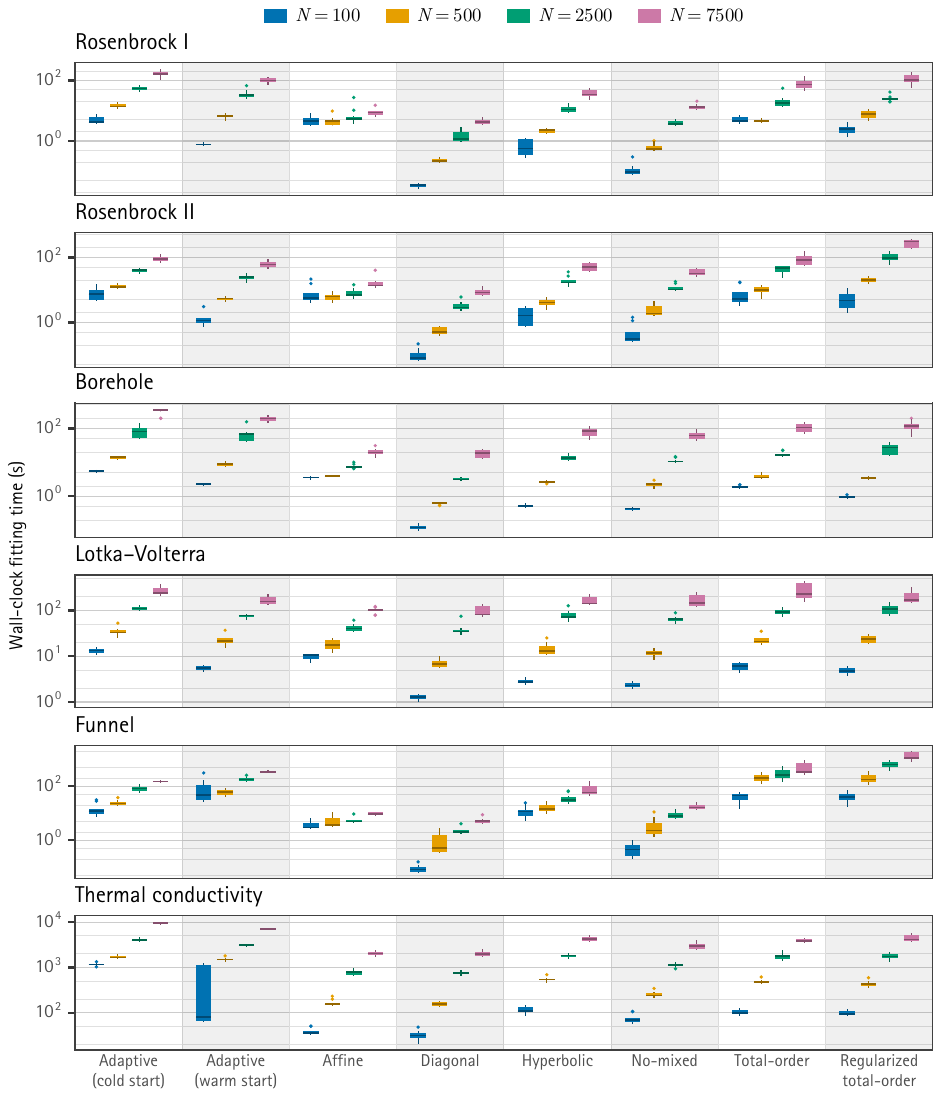}
    \caption{Wall-clock fitting time in seconds by map family and quadrature size $N$ for the six benchmark targets. Each box summarizes ten fitting replications. Panels use logarithmic vertical axes with target-specific limits.}
    \label{fig:benchmark-runtime-boxplots}
\end{figure}

\Cref{fig:benchmark-runtime-boxplots} shows that median wall-clock fitting time rises from the smallest to the largest design for every target and map family. For borehole, the hyperbolic map takes less time to fit than the cold-started adaptive map. For thermal conductivity at $N=100$, six of the ten warm-started adaptive runs reached the iteration limit during the initial quadratic no-mixed fit. These runs retained the 728-term starting basis and took about 1.0--1.4 minutes. The other four reached the 800-term cap through adaptive enrichment and took about 19--21 minutes. For thermal conductivity on the largest design, the median fitting times are about 1.2 hours for the regularized quadratic map and 2.7 hours for cold-started adaptation on the hardware described in \cref{sec:experimental-setup}.

\subsubsection{\texorpdfstring{Sensitivity to Regularization Parameters}{Sensitivity to Regularization Parameters}}\label{sec:regularization-sensitivity}

\begin{figure}[htbp]
    \centering
    \includegraphics{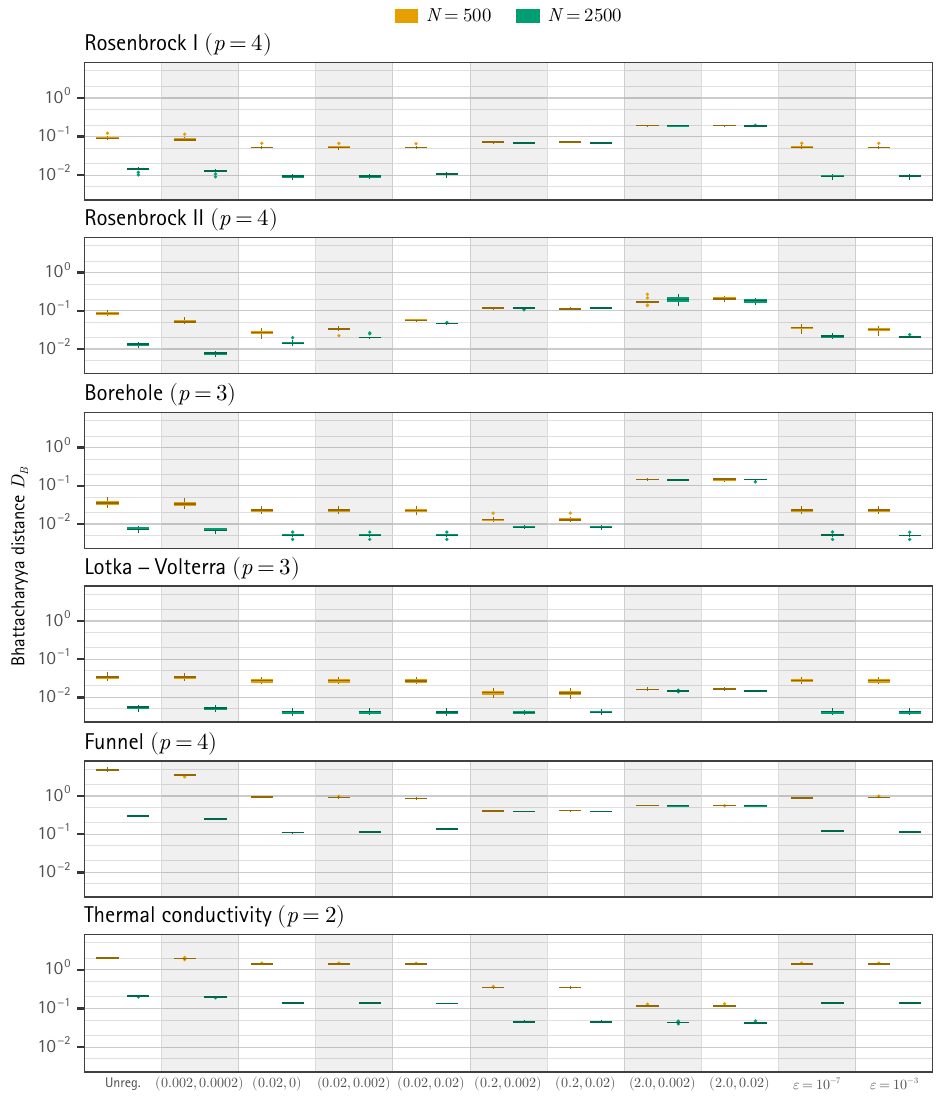}
    \caption{Held-out Bhattacharyya distances for total-order maps on all six benchmark targets at $N=500$ and $N=2500$.
    Boxes span the interquartile range, and center lines mark the medians across ten paired fitting replications.
    ``Unreg.'' denotes the matched unregularized baseline.
    Ordered pairs give $(\lambda_1,\lambda_2)$ at $\varepsilon=10^{-5}$.
    The final two settings vary $\varepsilon$ at $(\lambda_1,\lambda_2)=(0.02,0.002)$.}
    \label{fig:regularization-sensitivity}
\end{figure}

\Cref{fig:regularization-sensitivity} shows that at least one tested penalty improves on the unregularized median distance for every target at both quadrature sizes. On the smaller design, $(\lambda_1,\lambda_2)=(0.2,0.02)$ reduces the median distance by about $60\%$ for both borehole and Lotka--Volterra. The preferred penalty can change with quadrature size. For the funnel, increasing $\lambda_1$ from $0.02$ to $0.2$ at the smaller $\lambda_2$ improves accuracy on the smaller design and worsens it on the larger one.

The Rosenbrock~II results are sensitive to the $\ell_2$ penalty. With fixed $\lambda_1=0.02$, increasing $\lambda_2$ between its two positive settings more than doubles the median distance on the larger design. Changing the smoothing parameter $\varepsilon$ at fixed penalty weights has a smaller effect on median distance than varying $\lambda_1$ across the tested range.

For thermal conductivity, the quadratic total-order map has \num{3653} coefficients. At $N=500$, its median Bhattacharyya distance to the target drops from $2.05$ without regularization to $0.348$ with $(\lambda_1,\lambda_2)=(0.2,0.02)$. Increasing $\lambda_1$ to $2.0$ at the same $\lambda_2$ lowers the distance to $0.115$, close to the affine baseline's $0.111$. A direct comparison with the paired affine fits gives a median Bhattacharyya distance of $0.005$ between the induced densities, estimated using \num{8192} importance samples from each strongly regularized map. At $N=2500$, the same increase in $\lambda_1$ changes the median distance to the target from $0.045$ to $0.042$.

\section{Discussion}\label{sec:discussion}
The aggregate comparison shows that the accuracy--cost trade-off depends on the quadrature size. The affine baseline is competitive on the smallest design. On larger designs, hyperbolic truncation at $q=0.7$ often approaches the best observed accuracy at a fraction of the cost of adaptive enrichment. The no-mixed construction offers low fitting costs when an additive representation is sufficient. Diagonal maps provide a low-cost baseline with independent marginals.

Adaptive enrichment avoids prescribing the final basis structure in advance and generally provides high approximation accuracy. This flexibility comes at the cost of repeated enrichment and reoptimization. Warm-started adaptive maps are consistently competitive at $N=500$ and $N=2500$ and have lower median cost ratios than cold starts at both sizes.

For each target and quadrature size in the regularization sweep (\cref{sec:regularization-sensitivity}), the best tested penalty lowered the median held-out Bhattacharyya distance relative to the matched unregularized fits. The reductions were 42--94\% at $N=500$ and 28--80\% at $N=2500$. For each of the six targets, the relative improvement was larger at $N=500$. In the thermal conductivity problem at $N=500$, the strongest penalty yielded densities close to those of the affine baseline.

\subsection{Limitations}
Varying the quadrature size at a fixed polynomial degree shows how sensitive richer bases are to the integration budget. For the funnel, the improvement as $N$ increases is consistent with a better-resolved objective. The penalty sweep covered total-order maps at $N=500$ and $N=2500$ and varied the smoothing parameter $\varepsilon$ at one pair of penalty weights.

The main benchmark uses one configuration per target and map family, so different choices of polynomial degree, hyperbolic truncation parameter, or adaptive coefficient cap could shift the observed accuracy--cost trade-offs.


\subsection{Future Developments}

The results motivate joint adaptation of the polynomial basis and the integration rule. Adding map coefficients under a fixed integration budget can leave the KL divergence objective poorly resolved. Uniformly increasing the number of integration points can use costly posterior evaluations in regions that contribute little to the optimization. At each iteration, we could enrich the polynomial basis or refine the integration rule, depending on whether the dominant error arises from limited map expressiveness or inaccurate estimation of the objective and its gradient. Related adaptive and sparse integration strategies have been developed for reduced-basis \cite{chen2015}, polynomial chaos \cite{schillings2013}, and Hessian-based \cite{chen2017a} approximations of Bayesian posteriors.

Posterior-informed point selection could further improve the efficiency of this joint adaptation. Bayesian quadrature, for example, represents the integrand probabilistically and selects new evaluation points based on how much they are expected to reduce integration uncertainty \cite{osborne2012,song2025a}. Higher-order quadrature rules, including quasi-Monte Carlo point sets and sparse grids, may also be transported to non-product distributions using an intermediate transport approximation \cite{klebanov2026}. Both approaches could concentrate posterior evaluations in regions that are informative for refining the map while reducing the sensitivity of highly parameterized maps to a fixed set of integration points.

A second opportunity is to reuse posterior evaluations across successive map approximations. The sequential importance-weighted framework of \citet{sharp2026} constructs a sequence of intermediate targets and combines samples from successive transport approximations through multiple importance weighting. Integrating this strategy with sparse basis enrichment would avoid discarding evaluations after each enrichment step and could support the joint adaptation of the basis, integration rule, and intermediate target sequence.

For higher-dimensional inverse problems, gradient-based dimension reduction can identify the parameter directions most informed by the data \citep{zahm2022}. \citet{cui2023a} combine dimension reduction with a low-rank tensor-train approximation of the joint density of parameters and observations to construct conditional inverse Rosenblatt maps.

\section{Conclusion}\label{sec:conclusion}

This study investigated sparsity-promoting polynomial transport maps for Bayesian model updating using analytical and engineering benchmark problems. We compared fixed sparse truncations, regularization, and adaptive basis enrichment in terms of approximation accuracy and target evaluation counts over repeated fits at four quadrature sizes.

Hyperbolic truncation offers a favorable accuracy--cost trade-off at the larger quadrature sizes. Adaptive enrichment consistently achieves competitive accuracy at the intermediate sizes and typically requires more target evaluations. The affine baseline is competitive at the smallest size. The regularization study shows that the preferred penalty strength depends on the target and the number of quadrature points.

Overall, scalable transport-map construction requires the basis complexity to be matched to both the interaction structure of the target distribution and the available integration budget. Future work will pursue this joint adaptation while extending sparse transport-map construction to sequential settings.

\section*{Acknowledgements}

This work was supported by the Deutsche Forschungsgemeinschaft (DFG, German Research Foundation) through the International Research
Training Group IRTG 2657 ``Computational Mechanics Techniques in High
Dimensions'' (grant no.~433082294) and by dtec.bw -- Digitalization
and Technology Research Center of the Bundeswehr. dtec.bw is funded
by the European Union -- NextGenerationEU. JG also
acknowledges funding from the DFG under grant no.~588438754.

\section*{Data availability}
The transport map implementation is available at \url{https://github.com/JuliaUQ/TransportMaps.jl} \cite{transportmaps}. Upon publication, the examples and data from this study will be available at \url{https://github.com/lukasfritsch/Sparse-Transport-Maps} \cite{sparsetransportmaps}.

\appendix
\section{Importance Sampling-Based Estimation of the Bhattacharyya Distance}
\label{app:bhattacharyya}

{
To estimate the Bhattacharyya distance to the target, we use the
density $\pi_T = T_{\#}\rho$ induced by the fitted transport map $T$
as the importance sampling proposal. Let $\widetilde{\pi}$ denote the
unnormalized target density and write $\pi=\widetilde{\pi}/C$, where
$C=\int_{\mathcal{D}_{\boldsymbol{\Theta}}}
\widetilde{\pi}(\boldsymbol{\theta})\,\mathrm{d}\boldsymbol{\theta}$.
A reference draw $\boldsymbol{z}\sim\rho$ yields the proposal draw
$T(\boldsymbol{z})$ with importance weight
\begin{equation}
    \omega_T(\boldsymbol{z})
    =
    \frac{\widetilde{\pi}(T(\boldsymbol{z}))}
         {\pi_T(T(\boldsymbol{z}))}
    =
    \frac{\widetilde{\pi}(T(\boldsymbol{z}))
         \left|\det\nabla T(\boldsymbol{z})\right|}
         {\rho(\boldsymbol{z})}.
\end{equation}
The Bhattacharyya coefficient can be written as the reference-space
expectation \cite{olsen2007}
\begin{equation}
    \mathrm{BC}(\pi,\pi_T)
    =
    \int_{\mathcal{D}_{\boldsymbol{\Theta}}}
        \sqrt{\pi(\boldsymbol{\theta})\,\pi_T(\boldsymbol{\theta})}
        \,\mathrm{d}\boldsymbol{\theta}
    =
    C^{-1/2}\,\mathbb{E}_{\rho}\!\left[\sqrt{\omega_T(\boldsymbol{Z})}\right].
\end{equation}

We map $B=8$ independently scrambled Sobol' batches of size
$n_{\mathrm{Sobol}}=\num{8192}$ to the Gaussian reference space with the inverse standard
normal cumulative distribution function in each coordinate \cite{owen1997}.
Writing $\boldsymbol{z}^{(b,i)}$ for point $i$ in batch $b$, we compute the
pooled mean $\widehat A_T$ and the associated distance estimate
\begin{equation}
    \widehat A_T
    =
    \frac{1}{B n_{\mathrm{Sobol}}}\sum_{b=1}^B\sum_{i=1}^{n_{\mathrm{Sobol}}}
        \sqrt{\omega_T(\boldsymbol{z}^{(b,i)})},
    \qquad
    \widehat D_B(\pi,\pi_T)
    =
    -\log\widehat A_T + \tfrac12\log\widehat C.
    \label{eq:bhattacharyya-estimator}
\end{equation}
To estimate Monte Carlo error for a fixed map, we recompute
$-\log\widehat A_T$ eight times, each time omitting one scrambled batch and
pooling the remaining seven. We apply the jackknife standard error formula
to these eight values \cite[Eq.~(5.1)]{efron1981}.

We set $\widehat C=1$ for normalized targets. For each other target, we
estimate $C$ once by importance sampling with fresh draws from the map with
the largest $\widehat A_T$. This shared estimate adds the same constant to
all distances for that target, so it cancels in pairwise differences.
}

{
\section{Random-Field Discretization and Discrete Adjoint}
\label{app:rf-discretization}

\subsection{KLE eigenpairs and the lognormal transformation}

On the unit square, the covariance in \cref{eq:rf-covariance} factors as
\begin{equation}
    C_G(\boldsymbol{x},\boldsymbol{x}')
    =\sigma_G^2 R(x_1,x_1')R(x_2,x_2'),
    \qquad
    R(s,t)=\exp\!\left[-\frac{(s-t)^2}
        {2\ell_{\mathrm{corr}}^2}\right].
\end{equation}
Let $\Lambda_a^{(1\mathrm{D})}$ and $\psi_a$ denote the eigenvalues and corresponding orthonormal eigenfunctions
of the integral operator with kernel $R$ on $[0,1]$. Separability gives
the two-dimensional eigenpairs \cite{schwab2006}
\begin{equation}
    \Lambda_{ab}=\sigma_G^2\Lambda_a^{(1\mathrm{D})}\Lambda_b^{(1\mathrm{D})},
    \qquad
    \phi_{ab}(x_1,x_2)=\psi_a(x_1)\psi_b(x_2),
    \label{eq:rf-product-basis}
\end{equation}
We retain the $M$ pairs with the largest $\Lambda_{ab}$ in \cref{eq:rf-kle}.
We use the symmetric Nystr\"om discretization described by \citet{betz2014}
with $n_q=128$ Gauss--Legendre nodes $t_p$ and weights $w_p$ on $[0,1]$.
We construct the KLE basis independently of the finite-element mesh and
evaluate it at the required spatial points.

By orthonormality, the first $M$ modes contribute
$\sum_{j=1}^M\Lambda_j$ to the integrated Gaussian-field variance
\cite{betz2014}.
The retained fraction is
\begin{equation}
    \eta_G(M)
    =\frac{\sum_{j=1}^{M}\Lambda_j}
        {\int_{\Omega}C_G(\boldsymbol{x},\boldsymbol{x})
            \,\mathrm{d}\boldsymbol{x}}
    =\frac{\sum_{j=1}^{M}\Lambda_j}{\sigma_G^2|\Omega|}.
    \label{eq:rf-variance-retention}
\end{equation}
At a fixed location, $\widehat G_M$ is Gaussian with mean zero and
variance $v_M$. The lognormal moment identity \cite{lee1997} gives
$\mathbb{E}[\exp(\widehat G_M)]=\exp(v_M/2)$.
For a given $\bar{k}$, averaging $k_M$ over the prior for the KLE
coefficients therefore gives
\[
    \mathbb{E}[k_M(\boldsymbol{x})\mid\bar{k}]
    = \bar{k}\exp\!\left(-\tfrac12 v_M(\boldsymbol{x})\right)
             \exp\!\left(\tfrac12 v_M(\boldsymbol{x})\right)
    = \bar{k}.
\]
Without the correction, the pointwise median would be $\bar{k}$ and
the pointwise mean would be $\bar{k}\exp(v_M(\boldsymbol{x})/2)$,
which would vary with the local variance of the truncated field.
With the correction, the conditional variance is
\[
    \operatorname{Var}[k_M(\boldsymbol{x})\mid\bar{k}]
    =\bar{k}^2\bigl(\exp(v_M(\boldsymbol{x}))-1\bigr).
\]
The corresponding fraction of integrated conditional conductivity
variance, relative to the untruncated lognormal field, is
\begin{equation}
    \eta_k(M)
    =\frac{\int_{\Omega}\bigl(\exp(v_M(\boldsymbol{x}))-1\bigr)
        \,\mathrm{d}\boldsymbol{x}}
        {|\Omega|\bigl(\exp(\sigma_G^2)-1\bigr)}.
    \label{eq:rf-conductivity-variance-retention}
\end{equation}
We evaluate the integral in \cref{eq:rf-conductivity-variance-retention}
by tensor-product Gauss--Legendre quadrature using the nodes and weights
from the Nystr\"om discretization.
\Cref{fig:rf-variance-retention} shows that the first $25$ modes retain
$98.66\%$ of the integrated variance of the Gaussian field and $98.41\%$
of the integrated conditional variance of the lognormal conductivity.
\citet{uribe2020} discuss how the truncation order can affect posterior inference.

\begin{figure}[htbp]
    \centering
    \includegraphics{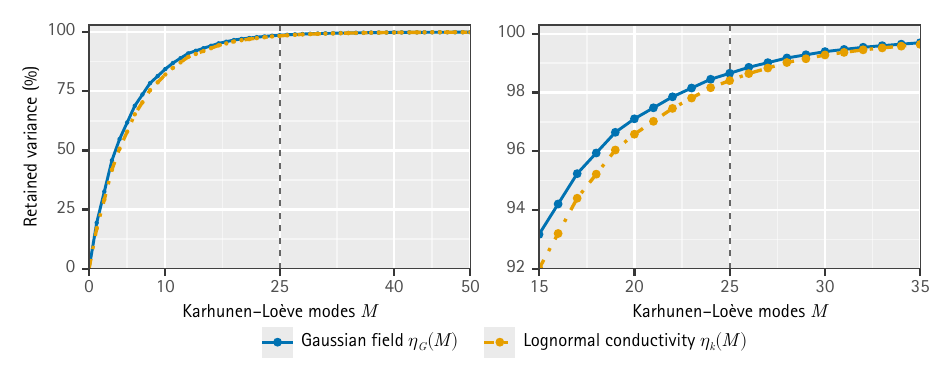}
    \caption{Retained fractions of integrated prior variance for the Gaussian
    field $G$ and the lognormal conductivity $k_M$ conditional on $\bar{k}$,
    as functions of the number of KLE modes $M$. The dashed vertical line
    marks the truncation used in the benchmark. The right panel shows the
    region around $M=25$ in more detail.}
    \label{fig:rf-variance-retention}
\end{figure}

\subsection{Discrete adjoint}

For source $F_r$, let $\boldsymbol{D}_r$ collect the corresponding
observations and let $\boldsymbol{e}_r=H\boldsymbol{u}_r-\boldsymbol{D}_r$
be the residual. The discrete adjoint $\boldsymbol{p}_r$
\cite{giles2003} satisfies
\begin{equation}
    K(\boldsymbol{\theta})^\top\boldsymbol{p}_r
    =\frac{1}{\sigma_{\mathrm{data}}^2}
        H^\top\boldsymbol{e}_r.
\end{equation}
The log-likelihood gradient is
\begin{equation}
    \frac{\partial\log\mathcal{L}}{\partial\theta_\ell}
    =\sum_{r=1}^2\boldsymbol{p}_r^\top
        \frac{\partial K}{\partial\theta_\ell}
        \boldsymbol{u}_r,
    \label{eq:rf-adjoint-gradient}
\end{equation}
where the stiffness sensitivities follow from the conductivity derivatives
\[
    \frac{\partial k_M}{\partial\theta_1}
        =s_{\bar{k}}k_M,
    \qquad
    \frac{\partial k_M}{\partial\theta_{j+1}}
        =\sqrt{\Lambda_j}\,\phi_j k_M,
    \qquad j=1,\ldots,M.
\]
We evaluate the contractions in \cref{eq:rf-adjoint-gradient} at the
element quadrature points. The two adjoint solves reuse the forward
Cholesky factorization.
Adding the gradient of the log prior gives the log-posterior gradient
$\nabla_{\boldsymbol{\theta}}\log p(\boldsymbol{\theta}|\boldsymbol{D})
    =\nabla_{\boldsymbol{\theta}}\log\mathcal{L}-\boldsymbol{\theta}$.
}


\section{\texorpdfstring{Thermal Conductivity Results}{Thermal Conductivity Results}}
\label{app:rf-results}

We use the regularized quadratic total-order map with $N=7500$ quadrature points because it achieved the smallest median Bhattacharyya distance across the tested map families and quadrature sizes for thermal conductivity (\cref{fig:benchmark-quadrature-boxplots}). We plot results from replication~4, whose distance was closest to that median. The transport-map estimates are based on 500 posterior draws. The TMCMC reference uses \num{10000} posterior particles.

\begin{figure}[!htbp]
    \centering
    \includegraphics{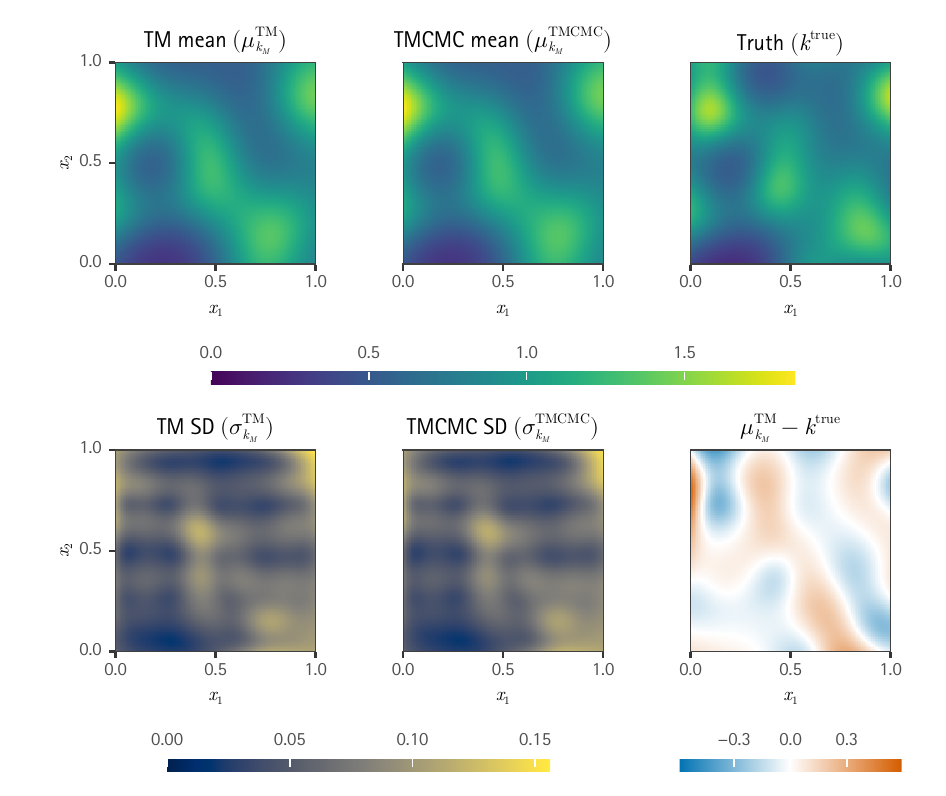}
    \caption{Conductivity fields evaluated directly from the
    KLE on a $121\times121$ grid over the unit
    square. The left and middle columns show the pointwise posterior mean
    $\mu_{k_M}$ (top) and standard deviation $\sigma_{k_M}$ (bottom).
    The left column uses 500 transport-map draws, and the middle column uses
    a subsample of 500 TMCMC reference particles. The right column shows the synthetic truth
    $k^{\mathrm{true}}$ (top) and the signed error
    $\mu_{k_M}^{\mathrm{TM}}-k^{\mathrm{true}}$ (bottom).}
    \label{fig:rf-conductivity-posterior}
\end{figure}

\begin{figure}[!htbp]
    \centering
    \includegraphics{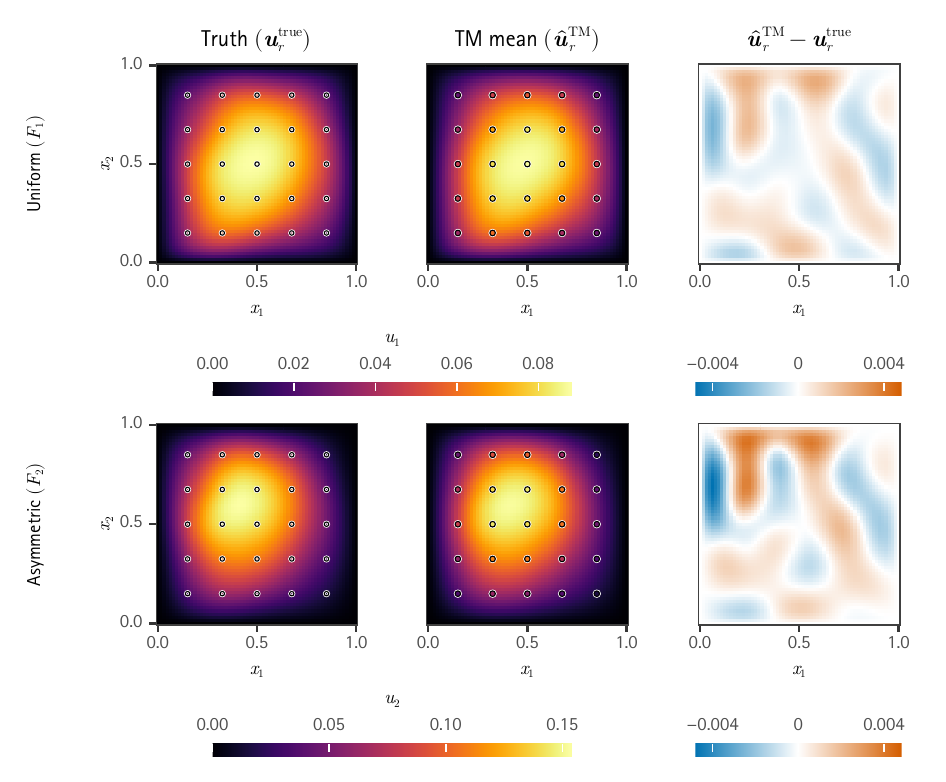}
    \caption{Temperature fields for the uniform heat source $F_1$ (top)
    and the asymmetric heat source $F_2$ (bottom). For each source $F_r$,
    $\bm{u}_r^{\mathrm{true}}$ denotes the synthetic truth computed on the
    $32\times32$ mesh. For the middle panels (TM mean), we average the
    standardized log-mean conductivity coordinate and the KLE
    coefficients over 500 posterior draws from the transport map fitted
    with the $16\times16$ inference model. We solve the heat equation at
    this mean parameter vector on the $32\times32$ mesh to obtain
    $\hat{\bm{u}}_r^{\mathrm{TM}}$. The right panels show the signed
    difference $\hat{\bm{u}}_r^{\mathrm{TM}}-\bm{u}_r^{\mathrm{true}}$.
    Open circles in the left panels mark the sensor locations, and
    filled circles in the middle panels show the observed temperatures
    on the shared temperature scale.}
    \label{fig:rf-temperature-posterior}
\end{figure}

\begin{figure}[!htbp]
    \centering
    \includegraphics{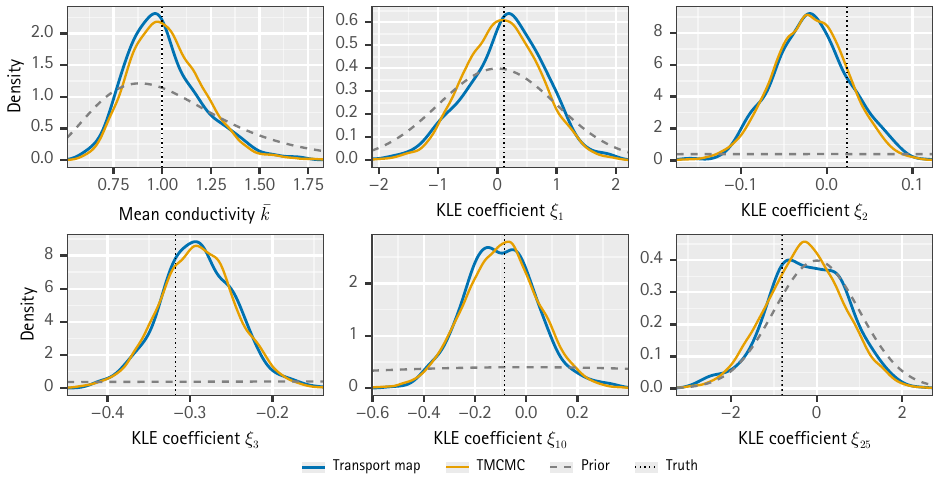}
    \caption{Marginal densities of the mean conductivity $\bar{k}$ and selected KLE coefficients $\xi_1$, $\xi_2$, $\xi_3$, $\xi_{10}$, and $\xi_{25}$. The transport-map and TMCMC posterior curves are kernel density estimates. Dashed curves show the corresponding prior densities, and vertical lines mark the parameter values used to generate the synthetic data.}
    \label{fig:rf-posterior-marginals}

    \par\medskip
    \includegraphics{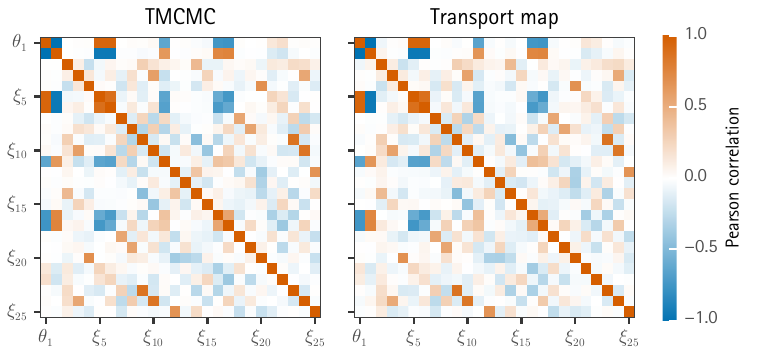}
    \caption{Posterior Pearson correlation matrices for the TMCMC reference (left) and the transport map (right). Each matrix covers all 26 inferred coordinates, starting with the standardized log-mean conductivity $\theta_1$ and followed by the 25 KLE coefficients $\xi_1,\ldots,\xi_{25}$. Both matrices use the same color scale from $-1$ to $1$.}
    \label{fig:rf-posterior-correlations}
\end{figure}

\clearpage

\bibliographystyle{elsarticle-num-names}
\bibliography{references}

\end{document}